\documentclass{aa}  

\usepackage{graphicx}
\usepackage{txfonts}
\usepackage{xcolor}
\usepackage{lipsum}
\usepackage{url}
\usepackage{subcaption}         
\usepackage{lscape}             
\usepackage{placeins}           
\usepackage{natbib}                       
\usepackage{cancel}
\usepackage{amsmath}
\usepackage[normalem]{ulem}

\newcommand{\stkout}[1]{\ifmmode\text{\sout{{\ensuremath{#1}}}}\else\sout{{#1}}\fi}

\usepackage[colorlinks=true,linkcolor=black,citecolor=black,urlcolor=black]{hyperref}
\usepackage{etoolbox} ﻿\makeatletter \csdef{bluebib@Tang2025}{} \csdef{bluebib@Yang2023CEERS}{} \csdef{bluebib@Greene2024UNCOVER}{} \csdef{bluebib@Kokorev2023UNCOVER}{} \csdef{bluebib@Kocevski2022CEERS}{} \csdef{bluebib@Kokorev2024A}{} \csdef{bluebib@Labbe2023}{} \csdef{bluebib@Zhang2024Analysis}{} \csdef{bluebib@Li2024Little}{} \csdef{bluebib@Kido2025Black}{} \csdef{bluebib@Zhang2025JWST}{} \csdef{bluebib@JADES_broad-line}{}  \AtEndEnvironment{thebibliography}{\color{black}} \makeatother 

\begin{document}

   \title{The fraction of AGN at $z \geq 5$: constraints from the DAWN JWST Archive}



   \author{ N. Laporte\inst{1}, 
        P. Montaigne \inst{1}, 
        F. E. Bauer \inst{2}, 
        C. Simmonds \inst{3}, 
        L. Tresse \inst{1}, 
        R. Pell\'o \inst{1}, 
        P. Tuan-Anh \inst{4},
        V. Bezbarua \inst{1},
        C.~Carvajal-Bohorquez \inst{1},
        L. Ciesla \inst{1}}

   \institute{Aix Marseille Univ, CNRS, CNES, LAM, Marseille, France\\
             \email{nicolas.laporte@lam.fr }
            \and Instituto de Alta Investigación, Universidad de Tarapacá, Casilla 7D, Arica, 1010000, Chile
            \and Departamento de Astronomía, Universidad de Chile, Camino El Observatorio 1515, Las Condes, Santiago, Chile 
            \and Vietnam National Space Center, Vietnam Academy of
            Science and Technology, 18 Hoang Quoc Viet, Hanoi, Vietnam 
 }

   \date{Received 30 April 2026 / Accepted 4 December 2026}

 
  \abstract
{{The incidence of active galactic nuclei (AGN) in the first billion years remains uncertain. Individual spectra often lack the sensitivity needed to distinguish weak accretion signatures from stellar emission, limiting estimates of the AGN contribution to reionisation.}}
{{We use rest-frame optical emission-line diagnostics to constrain the fraction of AGN in galaxies at $z\geq5$ observed with JWST/NIRSpec.}}
{{{We select PRISM and G395M spectra from the DAWN JWST Archive v4.5, requiring $21\leq m_{\mathrm{F444W}}<27$ and coverage of the relevant diagnostic lines. Sources explicitly targeted as AGN candidates are excluded. We construct inverse-variance-weighted sub-stacks of $K=30$ spectra, measure their emission lines and apply a Balmer-decrement attenuation correction.} Mixtures of star-forming galaxy and AGN models relate the fraction of AGN-like sub-stacks to the AGN number fraction.}}
{{{The PRISM sample contains 677 spectra at $5.0\leq z<6.7$; the G395M samples contain 199 spectra at $5.5\leq z<6.75$ and 167 at $6.75\leq z<9.3$. For the higher-redshift sample, the attenuation-corrected analysis uses the 159 spectra with common H$\gamma$ coverage. The AGN-like sub-stack fractions are $\sim$21\%, $\sim$35\% and $\sim$20\%, respectively. The PRISM and lower-redshift G395M calibrations give AGN fractions of $3.1^{+1.2}_{-0.9}\%$ and $5.7^{+2.7}_{-2.2}\%$, where the intervals describe dispersion among mock catalogues at fixed observed statistics. The higher-redshift result is compatible with zero AGN under the adopted metallicity distribution. A one-sided 5\% predictive-tail criterion gives conditional upper bounds of approximately $\sim$5\%, 11\% and 13\% for the three samples.}}}
{{These measurements favour low AGN number fractions within the adopted population models. {The constraints apply to the selected spectroscopic samples; relating them to the ionising photon budget additionally requires the AGN luminosity distribution and escape fraction.}}}

\titlerunning{The fraction of AGN at $z\geq5$}
\authorrunning{N. Laporte et al.}
\maketitle
\nolinenumbers

\section{Introduction}
\label{sec.introduction}
{
Identifying the sources responsible for cosmic reionisation remains an important goal of studies of the early Universe \citep[for a review, see][]{Ellis2025}. Young, metal-poor galaxies are expected to provide a substantial fraction of the required ionising photons \citep{Robertson2015,Finkelstein2019}. Accreting black holes offer an additional source of hard radiation, but their abundance and contribution at $z>5$ remain uncertain. Models allowing a large contribution from faint active galactic nuclei (AGN) depend on their luminosity distribution and ionising escape fractions \citep{Madau2024}, whereas other analyses {{favour a more limited} contribution \citep{Asthana2025,Jiang2025}.} Measuring {the incidence of AGN in} early galaxies is therefore a necessary step towards assessing their role in reionisation.

The near-infrared sensitivity of the \textit{James Webb Space Telescope} (JWST) has extended spectroscopic searches for AGN to galaxies well within the first billion years. NIRSpec provides access to rest-frame optical lines, including H$\beta$, [O III], H$\alpha$ and [N II], which complement ultraviolet diagnostics. Broad Balmer emission has revealed candidate accreting black holes in several high-redshift samples \citep{Kocevski2022CEERS,Kokorev2023UNCOVER,Yang2023CEERS,Greene2024UNCOVER,JADES_broad-line}. Narrow lines probe gas on larger scales and provide an independent route to identifying hard ionising spectra \citep{Scholtz2025}. High-ionisation lines such as \ion{N}{v} and \ion{Ne}{v} offer further evidence for AGN activity \citep{Chisholm2024,Mazzolari2025,Tang2025}.

Interpreting these signatures requires some care. The compact sources known as little red dots have often been associated with AGN, although the origin of their continua and broad lines remains debated \citep{Labbe2023,Kokorev2024A,Zhang2024Analysis,Li2024Little,Kido2025Black,Zhang2025JWST,Brazzini2025,Rusakov2026,Sneppen2026}. Narrow-line ratios also depend on metallicity, ionisation parameter and the shape of the ionising spectrum. Baldwin--Phillips--Terlevich diagrams \citep[BPT;][]{BPT} and related diagnostics separate regions occupied by different excitation mechanisms, but a position on the AGN side of a demarcation is not a unique identification of accretion: shocks and evolving interstellar-medium conditions can affect the same ratios \citep{Veilleux87,Kewley2001}.

Large public spectroscopic collections now make it possible to investigate weak AGN signatures statistically. The DAWN JWST Archive \citep[DJA;][]{Brammer_msaexp_NIRSpec_analyis_2022,2024Sci...384..890H,2025A&A...697A.189D} combines observations from numerous NIRSpec programmes. Stacking these spectra improves the sensitivity to lines that are difficult to measure in individual galaxies \citep{2024ApJ...976..193R,Meyer2025,Geris2026}. Random sub-stacks also retain information about {the diversity of emission-line properties within} a sample. Their classification, however, depends on the combined line emission: the fraction of AGN-like sub-stacks is not the fraction of galaxies hosting AGN. The conversion between these quantities must be calibrated using a specified population of galaxies and AGN.

In this paper, we use low- and medium-resolution NIRSpec spectra from DJA v4.5 to constrain AGN incidence at $z\geq5$. {We analyse three samples separately, using [O I]/H$\alpha$ with [O III]/H$\beta$ for PRISM and lower-redshift G395M spectra, and [Ne III]/[O II] with [O III]/H$\beta$ for higher-redshift G395M spectra.} We compare the observed sub-stack distributions with controlled mixtures of stellar and AGN photoionisation models.

Section~\ref{sec.data} describes the observations and sample selection. Section~\ref{sec.methods} presents the spectral measurements, attenuation correction and calibration. We report the AGN constraints in Sect.~\ref{sec.results} and discuss their interpretation and uncertainties in Sect.~\ref{sec.selection_scope}. Section~\ref{sec.conclusion} summarises our conclusions. Detailed selection and measurement checks are given in Appendix~\ref{app.validation}. All magnitudes are in the AB system.
\par}

\section{Data and sample selection}
\label{sec.data}
\begin{figure*}
\centering
\includegraphics[width=\textwidth]{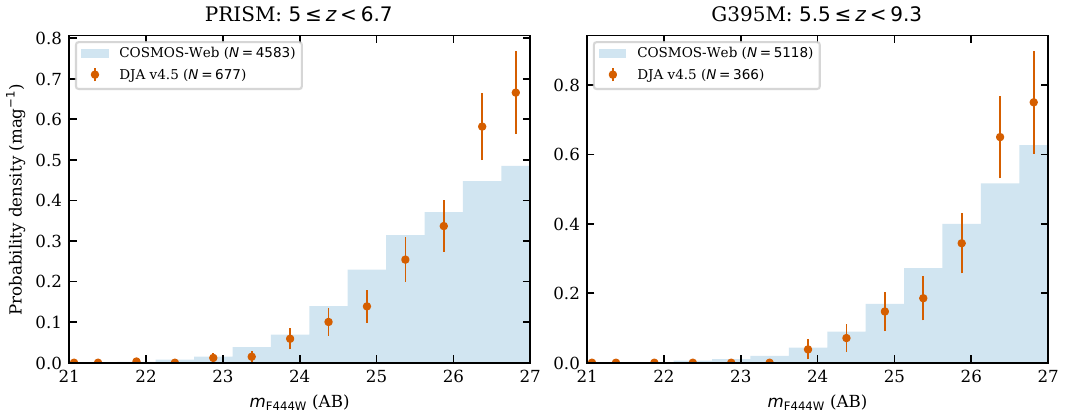}
\caption{F444W magnitude distributions of the final DJA v4.5 samples and COSMOS-Web \citep{Shuntov2025}, within $21\leq m_{\rm F444W}<27$. Left: PRISM at $5\leq z<6.7$ ($N=677$). Right: G395M at $5.5\leq z<9.3$ ($N=366$), combining the lower- and higher-redshift samples for this photometric comparison only. Explicitly AGN-targeted sources are excluded. COSMOS-Web uses matched LePHARE photometric-redshift intervals, F444W AUTO magnitudes, quality flags \texttt{warn\_flag}=0 and \texttt{flag\_star\_hsc}=0, LePHARE types 0 or 2, and positive finite fluxes and uncertainties, giving 4583 and 5118 objects. DJA uses total catalogue F444W fluxes. Distributions are normalised to unit integral.}
\label{fig.histo}
\end{figure*}

{
\subsection{DJA spectra and diagnostic coverage}
\label{sec.method_selection}
{We use the DJA v4.5 emission-line catalogue and associated NIRSpec spectra. We require catalogue grade 3, a positive usable F444W flux and $21\leq m_{\mathrm{F444W}}<27$. Sample membership is determined from reviewed redshifts where available, otherwise from visual redshifts with a catalogue fallback. The redshift used to align each spectrum is determined separately (Sect.~\ref{sec.alignment_audit}).}

{We select PRISM spectra at $5.0\leq z<6.7$, where the [O I], H$\alpha$, H$\beta$ and [O III] lines are accessible. G395M/F290LP supplies a lower-redshift comparison sample at $5.5\leq z<6.75$ using the same diagnostic, and a higher-redshift sample at $6.75\leq z<9.3$ using [Ne III], [O II], H$\beta$ and [O III]. The two G395M intervals are analysed separately. The small separation between the PRISM and higher-redshift G395M windows reflects the adopted diagnostic coverage, rather than a gap in the observations.}

{For every required line, we examine the valid spectral pixels within $\pm2$ effective full widths at half maximum (FWHM). We require at least 80\% usable wavelength overlap, at least three valid pixels and the complete window within the trusted wavelength range. The effective width combines 1.3 times the wavelength-dependent instrumental FWHM with an intrinsic velocity dispersion of 100\,km\,s$^{-1}$. This check accounts for detector gaps and edges that are not captured by nominal wavelength limits. We impose no individual detection threshold on the diagnostic lines.}

{Repeated observations are associated using catalogue identifiers, positions and visual-redshift consistency. We retain the longest exposure per counterpart and configuration. Ambiguous associations and unresolved redshift cases are excluded. Two bright PRISM sources, Abell 370 source 2101494 and CAPERS EGS source 9027, are excluded because the available imaging does not permit a secure assignment of the total F444W flux to the extracted spectrum. Details are given in Appendix~\ref{app.selection}.}

\subsection{Target selection and analysis samples}
\label{sec.agn_target_selection}
{DJA combines programmes with different scientific objectives. To reduce explicit AGN-targeting bias, we exclude sources selected or prioritised as AGN candidates in the programme supplying the retained spectrum. We use object-level information from the JADES DR4 AGN-priority metadata, the published UNCOVER candidate list \citep{Greene2024UNCOVER}, and the GNz7q target in programme 4762. We also exclude the G395M spectra of C3PO-46403 and C3PO-45290 (programme 5943), explicitly selected as little red dots \citep{Papovich2026C3PO}. Identifications are checked against spectral identifiers and sky coordinates. The criterion is programme-specific: the CAPERS PRISM counterpart of C3PO-46403 is retained because AGN-based prioritisation is not established for that observation; a subsequent AGN identification alone is not an exclusion criterion. Other galaxies in the same programmes are retained. This selection uses targeting information, independently of the line ratios measured here. Explicitly AGN-prioritised targets account for only approximately 1\% of each coverage-selected sample. Their exclusion removes a small, deliberately AGN-enriched component while retaining the other galaxies observed in the same programmes. Our constraints apply to the resulting spectroscopic samples, whose heterogeneous targeting prevents a direct extrapolation to a complete magnitude-selected population.}

{The coverage-selected parent samples contain 684 PRISM, 201 lower-redshift G395M and 169 higher-redshift G395M spectra. The targeting criterion removes seven, two and two spectra, respectively, corresponding to ten distinct targets because JADES-38147 appears in both configurations. Our analysis therefore uses 677 PRISM spectra, 199 lower-redshift G395M spectra and 167 higher-redshift G395M spectra. Their mean (median) redshifts are 5.6083 (5.5142), 5.9961 (5.9431) and 7.4763 (7.2945). The attenuation-corrected higher-redshift analysis uses the 159 spectra with common H$\gamma$ coverage. These sample sizes are listed in Table~\ref{tab.final_agn_fractions}.}

{We compare the F444W magnitude distributions of the final samples with COSMOS-Web in Fig.~\ref{fig.histo}, using the same redshift intervals and $21\leq m_{\rm F444W}<27$. Both surveys predominantly sample faint galaxies: 85.8\% of PRISM sources and 90.2\% of G395M sources have $25\leq m_{\rm F444W}<27$, compared with 77.7\% and 85.5\% in COSMOS-Web. The median magnitudes are 26.20 and 26.29 for PRISM and G395M, compared with 25.89 and 26.11 for their photometric comparison samples. Thus, our spectroscopy probes the same faint magnitude range, with a modest shift towards fainter objects, rather than a preferential selection of the brightest galaxies. This comparison supports the relevance of the samples to faint-galaxy studies.}
\par}

\section{Methods}
\label{sec.methods}
{
\subsection{Spectral alignment and stacking}
\label{sec.stacking}
\label{sec.alignment_audit}
{We determine local alignment redshifts from the H$\beta$+[O III] region when the fit is constrained, and retain the adopted visual or catalogue redshift otherwise. We jointly fit a linear continuum and pixel-integrated Gaussian line profiles, using vacuum wavelengths and the wavelength-dependent instrumental resolution. The [O III] doublet ratio is fixed at $F_{5007}/F_{4959}=2.98$. The fit profiles $\chi^2$ over a fixed set of native pixels. Alignment checks and the offsets relative to the membership redshifts are described in Appendix~\ref{app.alignment}.}

\subsubsection{Continuum subtraction}
\label{sec.continuum_convention}
{Our analysis code estimates and subtracts the continuum of each DJA flux-calibrated spectrum before stacking. For PRISM, we use a centred running median over 85 native pixels after edge trimming, excluding invalid fluxes and interpolating unsupported continuum estimates. This global estimate does not use an additional emission-line mask. {For G395M, we estimate the continuum at each pixel from the median flux in a surrounding window. The window extends on either side by approximately 2.5\% of the total number of native pixels, with a minimum of 51 pixels per side. The number of pixels per side is obtained by taking the integer part of this percentage and increasing it to the next odd integer if necessary. The minimum full window therefore contains 103 pixels.} Invalid pixels and emission-line regions are excluded; the masks are specified in Appendix~\ref{app.continuum}.}

{We retain the measured flux scale of each spectrum, without normalising by its continuum or line flux.} After resampling and smoothing, we compute the inverse-variance-weighted mean
\begin{equation}
 F_{\rm stack}(\lambda)=\frac{\sum_i W_i(\lambda)[F_i(\lambda)-C_i(\lambda)]}{\sum_i W_i(\lambda)},
\end{equation}
where $C_i$ is the continuum estimate and $W_i$ is the propagated inverse variance. Invalid pixels have zero weight. Native inverse variances are {capped at the 99th percentile} at each wavelength before propagation. {Each output wavelength bin must contain valid data from at least ten spectra and at least 5\% of the spectra in the stack, with this percentage converted to a count by rounding down.} We apply this procedure to both complete samples and random sub-stacks. The resulting line ratios reflect the weighted contributions of the galaxies. The measurement and covariance conventions are detailed in Appendix~\ref{app.continuum}.

\subsubsection{Resampling and covariance}
\label{sec.spectres}
{We use \texttt{SpectRes} version 2.2.2 \citep{Carnall2017SpectRes} to place the spectra on a common rest-frame grid. Flux densities are converted from $f_\nu$ to $f_\lambda=c f_\nu/\lambda_{\rm obs}^2$, with consistent wavelength and flux units. We then use $\lambda_{\rm rest}=\lambda_{\rm obs}/(1+z)$ and $f_{\lambda,\rm rest}=(1+z)f_{\lambda,\rm obs}$. This preserves the integrated observed line flux and does not convert it to luminosity. The rest-frame grid spacing is 4.84\,\AA\ for PRISM, 1.5\,\AA\ for lower-redshift G395M and 1.0\,\AA\ for higher-redshift G395M.}

{We retain the native bad-pixel masks and mask output bins without full usable support, preserving detector gaps and spectral edges. After resampling, we apply additional Gaussian smoothing with kernel resolving powers of 100 for PRISM and 1000 for G395M; resampling does not increase the instrumental resolving power. With resampling operator $A$ and smoothing operator $S$, the conditional measurement covariance is}
\begin{equation}
 C_{\rm out}=S A C_{\rm native} A^{\mathsf T}S^{\mathsf T}.
\end{equation}
{We retain the resulting off-diagonal correlations. The supplied native errors define the input diagonal covariance. Continuum uncertainty is assessed through noise realisations with continuum re-estimation for PRISM and a local fixed-rank median linearisation for G395M (Appendix~\ref{app.continuum}).}

\subsection{Emission-line measurements}
\label{sec.line_measurements}
{We fit a linear residual baseline around each emission-line region of a stack, excluding the line masks. For a line-integration interval $[a,b]$, the baseline is fitted over $[a-4(b-a),b+4(b-a)]$, clipped to the available wavelength grid. The integration and baseline intervals are listed in Table~\ref{tab.continuum_windows}. A linear fit requires at least ten unmasked finite pixels; otherwise we use their median as a constant baseline. A line integral requires at least three finite pixels. Signed weak-line fluxes are retained until diagnostic classification.}

The [O III] doublet is fitted with tied Gaussian components after local baseline subtraction, with $F_{5007}/F_{4959}=2.98$. {Throughout the diagnostic analysis, [O III]/H$\beta$ denotes $F_{5007}/F_{\mathrm{H}\beta}$, and [O II] denotes the sum of the $\lambda3726$ and $\lambda3729$ lines.} We use the same measurement prescription for complete stacks and sub-stacks. The integration windows and covariance treatment are detailed in Appendix~\ref{app.continuum}.

\subsection{Attenuation correction}
\label{sec.individual_balmer}
{Individual Balmer measurements are insufficiently constrained for reliable attenuation estimates in many spectra. Applying a correction derived from a weak individual H$\beta$ measurement can amplify noise and change that galaxy's contribution to the stack. We therefore estimate an effective attenuation separately for each sub-stack. Individual continuum-and-Balmer profile fits provide an additional assessment of the available information (Appendix~\ref{app.balmer}). No object-by-object SED-derived attenuation is used.}

{For PRISM and lower-redshift G395M, we use H$\alpha$/H$\beta$. We estimate H$\alpha$ from the measured H$\alpha$+[N II] blend by adopting $r=F_{6583}/F_{\mathrm{H}\alpha}=0.10$ and $F_{6583}/F_{6548}=2.96$, and dividing the blend flux by $1+r+r/2.96$. The value $r=0.10$ is a fiducial deblending assumption, not a measurement of the sample mean or an atomic ratio. It assigns 11.8\% of the blend to the [N II] doublet and supplies a common convention where a separate [N II] measurement is unavailable (see  \citet{Sandles2024Balmer} for a similar approach). We assess the sensitivity to the adopted [N II] correction by repeating the analysis with $r=0.05$ and 0.20; the impact on the inferred AGN fractions is discussed in Sect.~\ref{sec.error_budget}.}

With an intrinsic H$\alpha$/H$\beta=2.86$ and the attenuation curve of \citet{Calzetti2000},
\begin{equation}
 E(B-V)=\max\left[0,\frac{2.5\log_{10}[(F_{\mathrm{H}\alpha}/F_{\mathrm{H}\beta})/2.86]}{k(\mathrm{H}\beta)-k(\mathrm{H}\alpha)}\right].
\end{equation}
{Each line flux is corrected as $F_{\rm corr}(\lambda)=F_{\rm obs}(\lambda)10^{0.4k(\lambda)E(B-V)}$ before forming the diagnostic ratios. For higher-redshift G395M, we instead use H$\gamma$/H$\beta$ with an intrinsic ratio of 0.468. This analysis uses the same 159 spectra with usable H$\gamma$ coverage, without imposing an individual H$\gamma$ detection threshold.} 

{We use Calzetti as a reference prescription rather than assuming that it uniquely describes high-redshift nebular attenuation. We test the sensitivity to this choice using the SMC Bar curve of \citet{Gordon2003SMC}, with $R_V=2.74$, re-estimating $E(B-V)$ from each measured decrement. The results are discussed in Sect.~\ref{sec.error_budget}. We apply the attenuation correction consistently to all classifiable sub-stacks. Appendix~\ref{app.balmer} describes paired tests of its effect on the diagnostic classification and of the additional sensitivity to Balmer-decrement uncertainty; their conclusions are summarised in Sect.~\ref{sec.error_budget}.}

\subsection{Sub-stack classification}
\label{sec.mc_modeling}
\label{sec.mc_statistic}
\label{sec:Nspectra}
{We draw $K=30$ distinct spectra without replacement from each sample} and repeat the procedure to construct a distribution of sub-stacks. Different draws may share galaxies. The choice of $K$ balances improved weak-line sensitivity against the source-to-source diversity retained in smaller subsets. We use the same $K$ in the observational analysis and its calibration; it represents 4.4\%, 15.1\% and 18.9\% of the three attenuation-corrected samples, respectively.

{A draw is classifiable when its required ratios are defined and lie within the adopted diagnostic domain. We assess this trade-off with nested subsets of the final 677-source PRISM sample at $K=10$, 20, 30, 50 and 100 (Appendix~\ref{app.K}). The classifiable fraction rises from 75.0\% at $K=10$ to 84.4\% at $K=20$ and 86.7\% at $K=30$, with only a further 1.5 percentage-point gain at $K=50$. We adopt $K=30$ to obtain most of this gain while retaining greater diversity between subsets than larger stacks. This is an operational compromise, not a universal optimum. We fix it for all three samples and use the corresponding $K=30$ calibrations throughout.}

For each sub-stack, we measure the emission lines, apply the effective attenuation correction and classify the resulting ratios. We use the [O I] demarcation of \citet{Kewley2001} for PRISM and lower-redshift G395M, and the [Ne III]/[O II] demarcation of \citet{Arevalo-Gonzalez25} for higher-redshift G395M.  {{Sub-stacks for which the required diagnostic-line ratios cannot be measured are excluded from both the AGN-like and star-forming counts. The AGN-like fraction is therefore calculated only among classifiable sub-stacks.}} We define the observed statistic as
\begin{equation}
 \hat p_K=N_{\rm above}/N_{\rm valid},
\end{equation}
where $N_{\rm above}$ {is the number of} classifiable sub-stacks above the demarcation and $N_{\rm valid}$ is the total number of classifiable draws.

The quantity $\hat p_K$ describes mixtures of line emission. To infer an AGN number fraction, $f_{\rm AGN}$, we calibrate the relation $p_K(f_{\rm AGN})$ using simulated populations. {Increasing the number of subset draws improves the numerical estimate of $\hat p_K$ for the measured catalogue; it does not add independent galaxies or remove the dependence on $K$.}

\subsection{Model libraries and calibration}
\label{sec:method_validation}
{We generate a common library of 3584 star-forming galaxy (SFG) models with \textsc{BAGPIPES} \citep{BAGPIPES}, assuming delayed star-formation histories with a timescale of 5 Gyr. The grid uses total formed stellar masses of $10^6$, $10^7$, $10^8$ and $10^9\,M_\odot$, ages of 10, 132.5, 255 and 377.5 Myr, $A_V=0$, 0.25, 0.5 and 0.75 mag, and $\log U=-4$ to $-1$ in steps of 0.5. The metallicity nodes are $Z/Z_\odot=0.01$, 0.03, 0.05, 0.10, 0.20, 0.2575, 0.505 and 0.7525. Models are evaluated at a reference redshift of 5.5 to recover their line luminosities; this reference does not select the observed redshifts. Formed mass is the \texttt{massformed} parameter and differs from surviving stellar mass. The mass range encompasses low-mass systems studied with UNCOVER and JADES \citep{Chemerynska2024LowMass,Endsley2024Dwarf}; it defines the model library rather than a stellar-mass selection on the observed galaxies.}

The AGN library uses \textsc{Cloudy} \citep{CLOUDY} with the narrow-line-region modeling prescription of \citet{Feltre2016}. We adopt {an inner radius of 300 pc} and an open geometry appropriate to low covering fractions \citep{Maiolino2001}. The ionising spectral energy distribution (SED) is {a broken power law,} with ultraviolet/optical index $\alpha=-2.0$ to $-1.2$ \citep{Groves2004}. We vary hydrogen density over $10^2$--$10^4\,\mathrm{cm}^{-3}$ and the dust-to-metal mass ratio to account for depletion. Grain composition and size distributions follow \citet{Mathis1977} and \citet{Martin1991}. The library includes gas microturbulence of 0 or 100\,km\,s$^{-1}$ \citep{Mignoli2019}. Table~\ref{Table:Cloudy} lists the parameters.
{We retain the absolute line-luminosity scales of the two model libraries. For the SFG models, the BAGPIPES line fluxes at the reference redshift are converted to luminosities using $L_{\rm line}=4\pi D_L^2 F_{\rm line}$ and scaled linearly with the formed stellar mass. Cloudy line outputs are integrated luminosities in erg\,s$^{-1}$ and retain their supplied normalisation, with no additional AGN-to-SFG scaling factor. Each model's line ratios are multiplied by its own H$\beta$ luminosity, rather than assigning a common H$\beta$ luminosity to all models. Both populations are then converted to fluxes at the redshift of the assigned observed source before applying its profile-integrated weights. We use a flat $\Lambda$CDM cosmology with $H_0=70$\,km\,s$^{-1}$\,Mpc$^{-1}$ and $\Omega_{\rm m}=0.3$ for these conversions.}

{All three calibrations use the same 3584 SFG and 1512 AGN models. AGN models are sampled uniformly. SFG models are sampled uniformly within two metallicity groups, with the relative probabilities matched to each sample's redshift interval as described below. The remaining model-parameter grids and the luminosity convention are common to all three samples. For a chosen $f_{\rm AGN}$, we generate independent parent catalogues with the corresponding number of AGN and SFG models.} 

{Each calibration uses 1000 independent mock catalogues matched to its observed sample size ($N=677$, 199 or 159). We draw 2000 $K=30$ sub-stacks per catalogue and injected fraction, applying the sample-specific profile-integrated source weights, effective Balmer correction and diagnostic classification. These are line-flux mixtures, with no added continuum or measurement noise. They require no wavelength resampling. SpectRes is used whenever a spectral wavelength grid is changed in the observational processing or its validation.}

\begin{table}[t]
\caption{Parameters of the AGN model library}
    \centering
    \begin{tabular}{c|c}
         Parameter & Adopted values \\[0.15cm]
         \hline \\
         $\alpha$ & -2.0, -1.7, -1.4, -1.2 \\[0.15cm]
         $Z$ [$Z_{\odot}$] & 0.05, 0.07, 0.10, 0.50, 0.75, 1.00 \\[0.15cm]
         $\log U$ & -4.0, -3.5, -3.0, -2.5, -2.0, -1.5, -1.0 \\[0.15cm]
         $\log(n_{\mathrm{H}}$ / [cm$^{-3}$]) & 2, 3, 4 \\[0.15cm]
         $\xi_{\mathrm{d}}$ & 0.1, 0.3, 0.5 \\[0.15cm]
         $v_{\rm{micr}}$ [km s$^{-1}$] & 0, 100 \\[0.15cm]
    \end{tabular}
    
    \tablefoot{From top to bottom: power law index, metallicity, ionisation parameter, hydrogen density, dust-to-metal mass ratio, and microturbulence velocity.}
    \label{Table:Cloudy}
\end{table}

\subsection{Redshift-matched metallicity distributions}
\label{sec.g395m_calibration_method}
{We infer the SFG metallicity mixture separately in each redshift interval from stellar-metallicity posterior chains in UNCOVER DR4\footnote{\url{https://jwst-uncover.github.io/DR4.html}}. We require \texttt{use\_phot}=1 and the entire 16th--84th percentile redshift interval to lie within the corresponding selection. This gives 1023, 668 and 296 entries for the PRISM, lower-redshift G395M and higher-redshift G395M windows, respectively. Averaging the posterior probability of $Z_\star<0.1Z_\odot$ with equal weight per entry gives 70.89\%, 73.69\% and 70.92\%. We use 500 posterior samples per entry, excluding the appended maximum-likelihood solution. Rounding to whole percentages, we assign 71\%, 74\% and 71\% of SFG draws to model nodes with $Z/Z_\odot\leq0.1$, and the remaining 29\%, 26\% and 29\% to nodes above this threshold. In our BAGPIPES configuration, gas and stellar metallicities are tied. These mixtures are population prescriptions informed by photometric stellar-metallicity estimates, not direct measurements of the DJA gas-metallicity distributions.}

\subsection{Statistical inference}
\label{sec.uncertainty_method}
{
{We compare the observed fraction of AGN-like sub-stacks with simulations containing a known fraction of AGN galaxies. These are different quantities: a sub-stack combines the emission of 30 objects, so its classification does not directly count the AGN it contains. Where the observed fraction intersects the mean calibration, we obtain an estimate of the AGN number fraction. Intersections with the 16th--84th percentile calibration curves give the quoted range due to variation between simulated catalogues.}

{To derive an upper limit, we test a sequence of AGN number fractions. At each fraction, we generate 1000 independent catalogues with the same number of objects as the observed sample, and measure the AGN-like fraction using 2000 sub-stacks per catalogue. We then count how many catalogues produce an AGN-like fraction at or below the observed value. If fewer than 5\% do so, we reject the tested AGN fraction: it would almost always produce more AGN-like sub-stacks than observed. The upper limit is the largest tested fraction that is not rejected. In Fig.~\ref{fig.calibration}, the proportion of catalogues at or below the observation is denoted by}
\begin{equation}
 T(f)=\Pr(\hat p_{\rm sim}\leq\hat p_{\rm obs}\mid f,\mathcal M),
\end{equation}
{where $f$ is the injected AGN number fraction and $\mathcal M$ denotes the adopted population and processing assumptions. The 5\% rejection threshold is fixed; it is not the AGN fraction being tested. We evaluate the simulated grid directly, without extrapolating the calibration.}

{These estimates and upper limits describe the populations represented by our models. The simulations account for variation between independent catalogues at a fixed observed statistic. Measurement sensitivity is assessed separately by perturbing the spectra and remeasuring the lines, attenuation and diagnostic ratios together. Increasing the number of sub-stack draws improves numerical precision but does not add independent galaxies. The quoted limits therefore do not represent a full 95\% confidence interval including all observational and model uncertainties (Sect.~\ref{sec.error_budget}).}
\par}

\par}

\begin{figure*}[t]
\centering
\includegraphics[width=\textwidth]{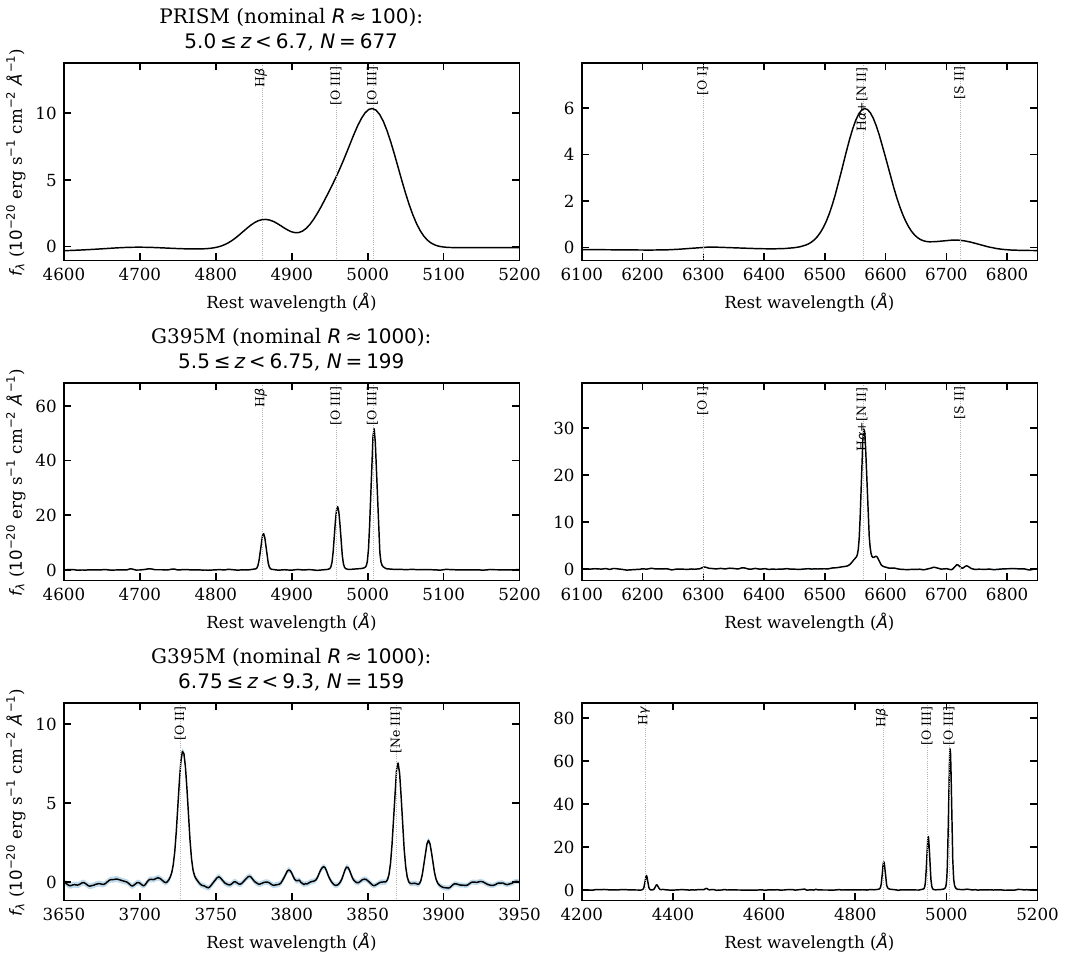}
\caption{Complete-sample continuum-subtracted stacks in the diagnostic line regions: PRISM (top, 677 spectra), lower-redshift G395M (middle, 199 spectra), and higher-redshift G395M with common H$\gamma$ coverage (bottom, 159 spectra). All sources satisfy $21\leq m_{\rm F444W}<27$ and the AGN-targeting exclusion. The same objects contribute to both panels in a row, with the wavelength-dependent weights and coverage masks of the diagnostic analysis. Black curves show flux density before attenuation correction; blue bands show the pointwise measurement scatter from 32 native-noise/continuum realisations for PRISM and the propagated conditional continuum, resampling and smoothing covariance for G395M. }
\label{fig.full_stack}
\end{figure*}

\section{Results}
\label{sec.results}
\begin{figure*}[t]
\centering
\includegraphics[width=\textwidth]{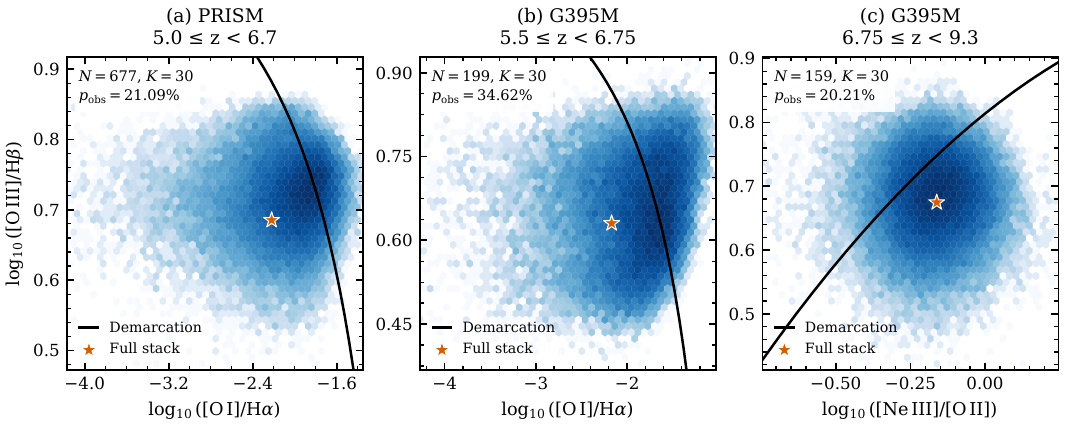}
\caption{{DJA v4.5 line-ratio distributions for $K=30$ sub-stacks: (a) PRISM at $5.0\leq z<6.7$ ($N=677$), (b) G395M at $5.5\leq z<6.75$ ($N=199$), and (c) the G395M common-Balmer sample at $6.75\leq z<9.3$ ($N=159$). Line ratios include the effective attenuation correction measured on each sub-stack. Darker blue indicates more realisations per hexagonal bin on a logarithmic scale, normalised independently in each panel. Orange stars mark the full stacks. Black curves show the adopted \citet{Kewley2001} [O I] and \citet{Arevalo-Gonzalez25} [Ne III]/[O II] demarcations. The H$\alpha$ estimate uses the adopted $F_{[\mathrm{N\,II}]6583}/F_{\mathrm{H}\alpha}=0.10$ convention. }}
\label{fig.bpt_mc}
\end{figure*}

\begin{figure*}[t]
\centering
\includegraphics[width=\textwidth]{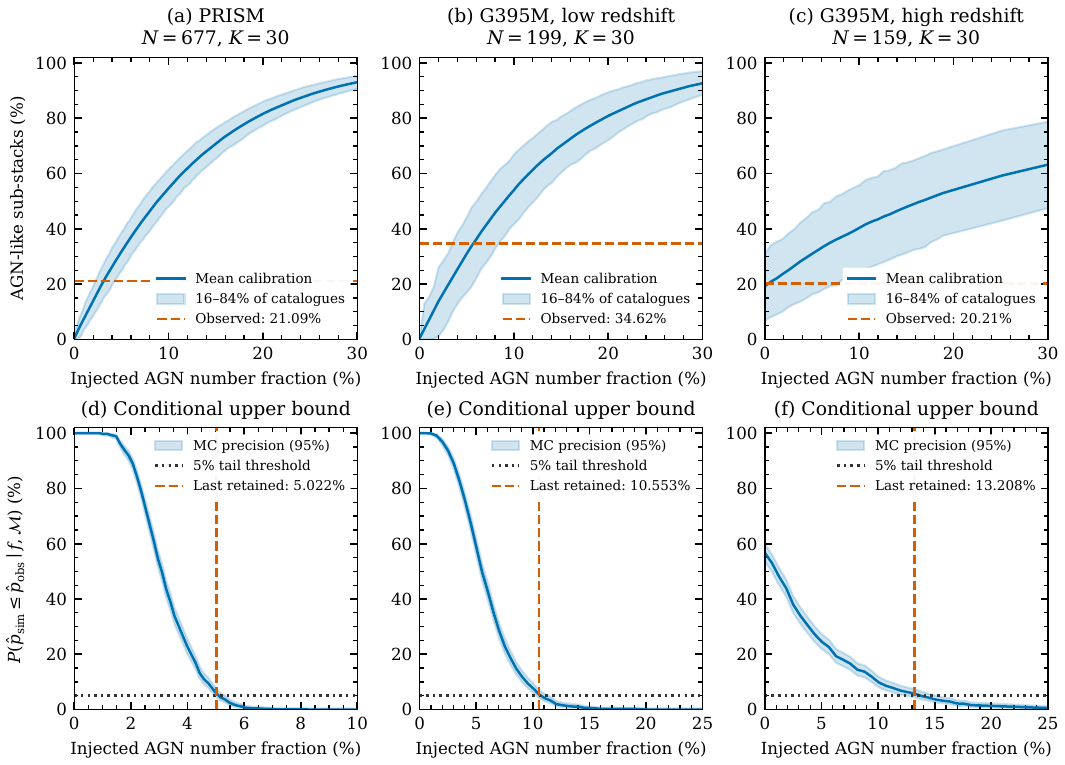}
\caption{Adopted flux-mixture calibrations and conditional upper bounds with $K=30$. Top: (a) PRISM [O I], (b) low-redshift G395M [O I], and (c) high-redshift G395M [Ne III]/[O II]. Each calculation uses 1000 mock catalogues matched to the observed sample size ($N=677$, 199 and 159, respectively), with 2000 sub-stacks per catalogue and injected fraction. Blue curves show the mean; shading spans the 16th--84th percentiles in all three panels. Orange horizontal lines mark the observed AGN-like statistics, 21.09\%, 34.62\% and 20.21\%. The top panels display the injected-fraction interval 0--30\%. Bottom: the corresponding lower-tail probabilities $T(f)=P(\hat p_{\rm sim}\leq\hat p_{\rm obs}\mid f,\mathcal M)$, with pointwise 95\% binomial intervals indicating Monte Carlo precision. The horizontal dotted lines mark $T=0.05$; vertical dashed lines mark the last retained grid fractions, 5.0222\%, 10.5528\% and 13.2075\%.}
\label{fig.calibration}
\label{fig.calibration.Arevalo}
\end{figure*}

{
\subsection{Observed diagnostic distributions}
\label{sec.historical_results}
Figure~\ref{fig.full_stack} shows the complete-sample PRISM and G395M stacks in the diagnostic wavelength regions. The G395M redshift intervals are shown separately so that each stack uses a single, well-defined diagnostic selection. The higher-redshift panel uses the same 159-source common-Balmer sample as the attenuation-corrected analysis.

{Figure~\ref{fig.bpt_mc} shows the distributions of attenuation-corrected line ratios for the three samples. For PRISM, 13,545 of 64,231 classifiable sub-stacks lie above the demarcation, giving $\hat p_K=21.09\%$. The corresponding values are 15,795/45,621 (34.62\%) for lower-redshift G395M and 13,387/66,247 (20.21\%) for the higher-redshift common-Balmer sample. Measurements from the complete stacks are shown for comparison. These percentages describe classified sub-stacks; the inferred galaxy-number fractions follow from the calibrations in Fig.~\ref{fig.calibration}.}

\subsection{PRISM and lower-redshift G395M}
\label{sec.oi_fractions}
{
{For PRISM, the observed AGN-like sub-stack fraction of 21.09\% corresponds to an AGN number fraction of $f_{\rm AGN}=3.1^{+1.2}_{-0.9}\%$ under the adopted calibration. The 2.2--4.3\% range describes the spread between simulated catalogues, as defined in Sect.~\ref{sec.uncertainty_method}. Applying the same simulation-based rejection rule gives an upper limit of approximately 5.0\%.}

{For lower-redshift G395M, the observed AGN-like sub-stack fraction of 34.62\% gives $f_{\rm AGN}=5.7^{+2.7}_{-2.2}\%$, with a corresponding range of 3.5--8.4\% and an upper limit of approximately 10.6\%. Fractions above these limits produce an AGN-like proportion at or below the observed value in fewer than 5\% of simulated catalogues. Although PRISM and lower-redshift G395M have different observed sub-stack fractions, their inferred AGN number fractions overlap within the calibration ranges. Both results use the common model libraries with the redshift-matched metallicity distributions described above.}
\par}

\subsection{Higher-redshift G395M}
\label{sec.g395m_bound}
{
{For the 159 spectra at $6.75\leq z<9.3$, 20.21\% of classifiable sub-stacks are AGN-like. Simulated catalogues containing only star-forming galaxies already produce a mean AGN-like fraction of 19.26\%; 56.7\% of these catalogues give a fraction at or below the observed value. The observation can therefore be explained without requiring AGN, because mixtures of star-forming emission can also fall in the AGN-like region of this diagnostic.}

{This does not establish that the AGN fraction is exactly zero. Populations containing some AGN can also reproduce the observation. Our simulations give an upper limit of approximately 13.2\%: above this limit, fewer than 5\% of catalogues produce an AGN-like fraction as low as observed. We therefore report an upper limit for this sample, rather than a detection of a non-zero AGN fraction. Table~\ref{tab.final_agn_fractions} summarises the three constraints, all conditional on the adopted population models.}
\par}

\par}

\begin{table*}[t]

\centering
\caption{{AGN constraints for the diagnostic samples ($K=30$).}}
\label{tab.final_agn_fractions}
\begin{tabular}{lccccc}\hline
Sample & Redshift interval & $N$ & AGN-like sub-stacks & Inferred $f_{\rm AGN}$ & Conditional upper bound\\\hline
PRISM [O I] & {$5.0\leq z<6.7$} & {677} & {21.09\%} & {$3.1^{+1.2}_{-0.9}\%$} & {$\lesssim5.0\%$}\\
G395M [O I] & {$5.5\leq z<6.75$} & {199} & {34.62\%} & {$5.7^{+2.7}_{-2.2}\%$} & {$\lesssim10.6\%$}\\
G395M [Ne III]/[O II] & {$6.75\leq z<9.3$} & {159} & {20.21\%} & {Consistent with zero} & {$\lesssim13.2\%$}\\\hline
\end{tabular}
\tablefoot{The high-redshift row uses the common-Balmer subset of the 167-object diagnostic sample. All samples have $21\leq m_{\rm F444W}<27$. Asymmetric intervals are intersections with 16th--84th percentile calibration envelopes at the fixed observed statistic. Upper bounds use the one-sided 5\% predictive-tail criterion. All three calibrations use the same SFG and AGN libraries, with redshift-matched low/high-metallicity SFG probabilities of 71/29, 74/26 and 71/29, respectively.}
\end{table*}

\section{Discussion}
\label{sec.selection_scope}
{
\subsection{From mixed line emission to AGN incidence}
The calibration relates two different quantities. The injected fraction $f_{\rm AGN}$ counts AGN models among the galaxies, whereas $p_K$ counts sub-stacks whose combined line emission falls above a demarcation. Adding fluxes, forming ratios and applying a classification threshold are non-linear operations. Consequently, the two fractions need not be equal. Star-forming emission can dilute the signature of several AGN, while a few luminous AGN can make a strong contribution to a stack. The model line ratios, relative luminosities, weights and subset size all influence the relation.

{This behaviour follows the same flux-mixing principle as the starburst--AGN sequences studied by \citet{Davies2014Mixing} and the dilution of optical AGN signatures by star formation discussed by \citet{Trump2015Dilution}. The importance of relative AGN and stellar emission for BPT selection is also apparent at $z\simeq2.3$ \citep{Coil2015MOSDEF}. Those studies concern individual galaxies or spatial regions; here the mixed emission comes from sub-stacks of galaxies. They support the physical interpretation of the calibration, without providing a universal conversion between a classified-stack fraction and an AGN number fraction.}

\subsection{Sample scope and reionisation}
{The PRISM and lower-redshift G395M results favour low AGN number fractions under the adopted models. The higher-redshift sample is consistent with zero AGN and places a conditional upper bound on their incidence. These constraints concern galaxies meeting the magnitude, redshift and spectral-coverage selection, after exclusion of documented AGN-priority targets. The comparison with COSMOS-Web describes their magnitude distribution, but the heterogeneous targeting of DJA programmes prevents treating them as a complete census of high-redshift galaxies. Other selection priorities and incomplete targeting metadata may remain. Crowding and multiple lensed images introduce further uncertainty in counterpart associations.}

{The samples also probe different stages of cosmic history. PRISM includes galaxies near or after the end of reionisation, for which Ly$\alpha$-forest measurements favour a late transition near $z\simeq5.3$ \citep{Bosman2022}. Its [O I] result is therefore a lower-redshift comparison to the higher-redshift G395M constraint, not a measurement of a single population across reionisation.}

{An AGN number fraction alone does not determine the ionising emissivity. This requires the AGN luminosity distribution, spectral shapes and escape fractions. For example, \citet{Jiang2025} infer a subdominant contribution at $7.15\leq z\leq7.75$ from rest-frame UV point-source and extended-light decomposition, whereas \citet{Madau2024} construct AGN-dominated reionisation models with an incidence of order 10--15\% and high escape fractions. Our number-fraction constraints should therefore be combined with luminosity and escape-fraction measurements before drawing conclusions about the photon budget.} Stacked broad-H$\alpha$ searches, such as \citet{Geris2026} at $3<z<7$, provide complementary information on faint accretion, although their diagnostic and selection differ from the narrow-line analysis used here.

\subsection{Uncertainties and model dependence}
\label{sec.error_budget}
{The three samples provide complementary constraints on AGN incidence with an explicitly defined statistical interpretation. Independent mock catalogues account for population-realisation scatter at each observed sample size. Their calibration envelopes yield the quoted ranges, while a common one-sided 5\% predictive-tail criterion provides the upper bounds. This consistent treatment allows the PRISM and G395M results to be compared within their respective population models.}

{Attenuation has a modest effect on the observed diagnostic classifications. On identical sub-stacks, applying the adopted correction lowers the AGN-like fraction by 1.22, 0.36 and 1.54 percentage points for PRISM, lower-redshift G395M and higher-redshift G395M, respectively (Appendix~\ref{app.balmer}). Replacing the Calzetti prescription with the SMC Bar curve of \citet{Gordon2003SMC}, with $R_V=2.74$, and re-estimating $E(B-V)$ changes these fractions from 21.09\%, 34.62\% and 20.21\% to 20.10\%, 34.26\% and 19.96\%, respectively. The same draws remain classifiable, and the change is less than one percentage point for each sample.}

{The spectral analysis retains correlations introduced by SpectRes and smoothing and assesses continuum and attenuation uncertainties jointly. On the final samples, re-estimating the Balmer correction in paired spectral perturbations changes the classified-subset statistic by less than 0.24 percentage points relative to fixing the decrement (Appendix~\ref{app.balmer}). The additional effect of decrement uncertainty is therefore small in this control. Weak-line measurements, including [O I], remain sensitive to the adopted baseline and line profiles.}

{We test the adopted [N II] correction by repeating both the observed classification and its calibration with $r=0.05$, 0.10 and 0.20, re-estimating attenuation while retaining identical subsets, model populations and weights. Relative to $r=0.10$, the median BPT shifts remain below 0.05 dex along either axis. The consistently recalibrated AGN fractions span 2.64--4.00\% for PRISM and 5.31--6.31\% for lower-redshift G395M. These central estimates remain within the fiducial 16th--84th percentile calibration intervals of 2.22--4.29\% and 3.46--8.38\%, respectively. The corresponding conditional upper bounds span 4.6--6.1\% and 10.1--11.1\%. The inference of low AGN incidence is therefore preserved across the tested deblending assumptions. This sensitivity is reported separately and is not included in the fiducial error bars.} 

{The inferred number fractions are conditional on the adopted stellar and AGN photoionisation libraries, their relative integrated-line luminosities, and the metallicity distribution. The calibrations link stellar and gas metallicity through the BAGPIPES prescription. An effective stack-level attenuation correction describes the combined emission; it need not equal the result of correcting each constituent galaxy separately. These assumptions specify the population being tested and the physical information required to refine the constraints.}

{The quoted intervals and bounds describe mock-catalogue dispersion at a fixed observed statistic; they do not marginalise over all measurement and population-model uncertainties and are not complete observational 95\% confidence limits. The spectral perturbation controls are reported separately from this population dispersion. Covariance propagation is conditional on the supplied native errors and, for the G395M median continuum, its local order statistics. This separation keeps numerical Monte Carlo precision, measurement sensitivity and population inference distinct.}
\par}

\section{Conclusions}
\label{sec.conclusion}
{
We have used DJA v4.5 PRISM and G395M spectra to investigate AGN incidence at $z\geq5$. Our selection requires $21\leq m_{\mathrm{F444W}}<27$ and usable diagnostic-line coverage, and excludes sources explicitly targeted as AGN candidates. The analysis combines continuum-subtracted spectra in $K=30$ sub-stacks, measures an effective Balmer attenuation for each sub-stack, and calibrates its diagnostic classification with mixtures of SFG and AGN line emission.

{For 677 PRISM spectra at $5.0\leq z<6.7$, we infer $f_{\rm AGN}=3.1^{+1.2}_{-0.9}\%$, with a conditional upper bound of approximately 5.0\%. The 199 lower-redshift G395M spectra at $5.5\leq z<6.75$ give $5.7^{+2.7}_{-2.2}\%$ and an upper bound of approximately 10.6\%. The quoted intervals describe calibration-envelope dispersion at fixed observed statistics. For the 159 higher-redshift G395M spectra with common Balmer coverage at $6.75\leq z<9.3$, the observed classification fraction is compatible with zero AGN under the adopted 71/29 SFG metallicity mixture, and the conditional upper bound is approximately 13.2\%.}

These results show how stacked narrow-line diagnostics can constrain AGN incidence in samples where individual weak-line measurements are difficult. Their population interpretation depends on the relative line luminosities and physical properties of the calibration models. The resulting number fractions provide one ingredient for assessing the role of AGN in reionisation; luminosities and ionising escape fractions are also required.
\par}

\begin{acknowledgements}
Authors thank Olivier Ilbert and Patrice Theul\'e for useful discussions. This work is supported by an ECOS-Sud grant (C24U02). FEB gratefully acknowledges funding from ANID CATA BASAL FB210003, FONDECYT Regular 1241005, and ECOS-ANID ECOS240037. The data products presented herein were retrieved from the Dawn JWST Archive (DJA). DJA is an initiative of the Cosmic Dawn Center (DAWN), which is funded by the Danish National Research Foundation under grant DNRF140. {AI-assisted tools were used to support code development and language editing. The authors are responsible for verifying the analyses, interpretations and final manuscript.} 
      
\end{acknowledgements}
\bibliographystyle{aa}
\bibliography{AGN_fraction.bib}

@ARTICLE{Robertson2015,
       author = {{Robertson}, Brant E. and {Ellis}, Richard S. and {Furlanetto}, Steven R. and {Dunlop}, James S.},
        title = "{Cosmic Reionization and Early Star-forming Galaxies: A Joint Analysis of New Constraints from Planck and the Hubble Space Telescope}",
      journal = {\apjl},
         year = 2015,
        month = apr,
       volume = {802},
       number = {2},
          eid = {L19},
        pages = {L19},
          doi = {10.1088/2041-8205/802/2/L19},
archivePrefix = {arXiv},
       eprint = {1502.02024},
 primaryClass = {astro-ph.CO},
       adsurl = {https://ui.adsabs.harvard.edu/abs/2015ApJ...802L..19R}
}

@ARTICLE{Mignoli2019,
       author = {{Mignoli}, M. and {Feltre}, A. and {Bongiorno}, A. and {Calura}, F. and {Gilli}, R. and {Vignali}, C. and {Zamorani}, G. and {Lilly}, S.~J. and {Le F{\`e}vre}, O. and {Bardelli}, S. and {Bolzonella}, M. and {Bordoloi}, R. and {Le Brun}, V. and {Caputi}, K.~I. and {Cimatti}, A. and {Diener}, C. and {Garilli}, B. and {Koekemoer}, A.~M. and {Maier}, C. and {Mainieri}, V. and {Peng}, Y. and {P{\'e}rez Montero}, E. and {Silverman}, J.~D. and {Zucca}, E.},
        title = "{Obscured AGN at 1.5 < z < 3.0 from the zCOSMOS-deep Survey . I. Properties of the emitting gas in the narrow-line region}",
      journal = {\aap},
         year = 2019,
        month = jun,
       volume = {626},
          eid = {A9},
        pages = {A9},
          doi = {10.1051/0004-6361/201935062},
archivePrefix = {arXiv},
       eprint = {1903.11085},
 primaryClass = {astro-ph.GA},
       adsurl = {https://ui.adsabs.harvard.edu/abs/2019A&A...626A...9M}
}

@ARTICLE{Groves2004,
       author = {{Groves}, Brent A. and {Dopita}, Michael A. and {Sutherland}, Ralph S.},
        title = "{Dusty, Radiation Pressure-Dominated Photoionization. I. Model Description, Structure, and Grids}",
      journal = {\apjs},
         year = 2004,
        month = jul,
       volume = {153},
       number = {1},
        pages = {9-73},
          doi = {10.1086/421113},
archivePrefix = {arXiv},
       eprint = {astro-ph/0404175},
 primaryClass = {astro-ph},
       adsurl = {https://ui.adsabs.harvard.edu/abs/2004ApJS..153....9G}
}

@INPROCEEDINGS{Martin1991,
       author = {{Martin}, P.~G. and {Rouleau}, F.},
        title = "{Extreme Ultraviolet Opacity with Interstellar Dust}",
    booktitle = {Extreme Ultraviolet Astronomy},
         year = 1991,
       editor = {{Malina}, Roger F. and {Bowyer}, Stuart},
        month = jan,
        pages = {341},
       adsurl = {https://ui.adsabs.harvard.edu/abs/1991eua..coll..341M}
}

@ARTICLE{Mathis1977,
       author = {{Mathis}, J.~S. and {Rumpl}, W. and {Nordsieck}, K.~H.},
        title = "{The size distribution of interstellar grains.}",
      journal = {\apj},
         year = 1977,
        month = oct,
       volume = {217},
        pages = {425-433},
          doi = {10.1086/155591},
       adsurl = {https://ui.adsabs.harvard.edu/abs/1977ApJ...217..425M}
}

@ARTICLE{Maiolino2001,
       author = {{Maiolino}, R. and {Marconi}, A. and {Oliva}, E.},
        title = "{Dust in active nuclei. II. Powder or gravel?}",
      journal = {\aap},
         year = 2001,
        month = jan,
       volume = {365},
        pages = {37-48},
          doi = {10.1051/0004-6361:20000012},
archivePrefix = {arXiv},
       eprint = {astro-ph/0010066},
 primaryClass = {astro-ph},
       adsurl = {https://ui.adsabs.harvard.edu/abs/2001A&A...365...37M}
}

@ARTICLE{Feltre2016,
       author = {{Feltre}, A. and {Charlot}, S. and {Gutkin}, J.},
        title = "{Nuclear activity versus star formation: emission-line diagnostics at ultraviolet and optical wavelengths}",
      journal = {\mnras},
         year = 2016,
        month = mar,
       volume = {456},
       number = {3},
        pages = {3354-3374},
          doi = {10.1093/mnras/stv2794},
archivePrefix = {arXiv},
       eprint = {1511.08217},
 primaryClass = {astro-ph.GA},
       adsurl = {https://ui.adsabs.harvard.edu/abs/2016MNRAS.456.3354F}
}

@ARTICLE{Finkelstein2019,
       author = {{Finkelstein}, Steven L. and {D'Aloisio}, Anson and {Paardekooper}, Jan-Pieter and {Ryan}, Jr., Russell and {Behroozi}, Peter and {Finlator}, Kristian and {Livermore}, Rachael and {Upton Sanderbeck}, Phoebe R. and {Dalla Vecchia}, Claudio and {Khochfar}, Sadegh},
        title = "{Conditions for Reionizing the Universe with a Low Galaxy Ionizing Photon Escape Fraction}",
      journal = {\apj},
         year = 2019,
        month = jul,
       volume = {879},
       number = {1},
          eid = {36},
        pages = {36},
          doi = {10.3847/1538-4357/ab1ea8},
archivePrefix = {arXiv},
       eprint = {1902.02792},
 primaryClass = {astro-ph.CO},
       adsurl = {https://ui.adsabs.harvard.edu/abs/2019ApJ...879...36F}
}

@ARTICLE{BPT,
       author = {{Baldwin}, J.~A. and {Phillips}, M.~M. and {Terlevich}, R.},
        title = "{Classification parameters for the emission-line spectra of extragalactic objects.}",
      journal = {\pasp},
         year = 1981,
        month = feb,
       volume = {93},
        pages = {5-19},
          doi = {10.1086/130766},
       adsurl = {https://ui.adsabs.harvard.edu/abs/1981PASP...93....5B}
}

@ARTICLE{JADES_broad-line,
       author = {{Juod{\v{z}}balis}, Ignas and {Maiolino}, Roberto and {Baker}, William M. and {Lake}, Emma Curtis and {Scholtz}, Jan and {D'Eugenio}, Francesco and {Trefoloni}, Bartolomeo and {Isobe}, Yuki and {Tacchella}, Sandro and {Bunker}, Andrew J. and {Carniani}, Stefano and {Charlot}, St{\'e}phane and {Jones}, Gareth C. and {Parlanti}, Eleonora and {Perna}, Michele and {Rinaldi}, Pierluigi and {Robertson}, Brant and {{\"U}bler}, Hannah and {Venturi}, Giacomo and {Willott}, Chris},
        title = "{JADES: comprehensive census of broad-line AGN from Reionization to Cosmic Noon revealed by JWST}",
      journal = {\mnras},
         year = 2026,
        month = jan,
          doi = {10.1093/mnras/stag086},        volume = {546},         pages = {stag086},
archivePrefix = {arXiv},
       eprint = {2504.03551},
 primaryClass = {astro-ph.GA},
       adsurl = {https://ui.adsabs.harvard.edu/abs/2026MNRAS.tmp...94J}
}

@ARTICLE{Scholtz2025,
       author = {{Scholtz}, Jan and {Maiolino}, Roberto and {D'Eugenio}, Francesco and {Curtis-Lake}, Emma and {Carniani}, Stefano and {Charlot}, Stephane and {Curti}, Mirko and {Silcock}, Maddie S. and {Arribas}, Santiago and {Baker}, William and {Bhatawdekar}, Rachana and {Boyett}, Kristan and {Bunker}, Andrew J. and {Chevallard}, Jacopo and {Circosta}, Chiara and {Eisenstein}, Daniel J. and {Hainline}, Kevin and {Hausen}, Ryan and {Ji}, Xihan and {Ji}, Zhiyuan and {Johnson}, Benjamin D. and {Kumari}, Nimisha and {Looser}, Tobias J. and {Lyu}, Jianwei and {Maseda}, Michael V. and {Parlanti}, Eleonora and {Perna}, Michele and {Rieke}, Marcia and {Robertson}, Brant and {Del Pino}, Bruno Rodr{\'\i}guez and {Sun}, Fengwu and {Tacchella}, Sandro and {{\"U}bler}, Hannah and {Venturi}, Giacomo and {Williams}, Christina C. and {Willmer}, Christopher N.~A. and {Willott}, Chris and {Witstok}, Joris},
        title = "{JADES: A large population of obscured, narrow-line active galactic nuclei at high redshift}",
      journal = {\aap},
         year = 2025,
        month = may,
       volume = {697},
          eid = {A175},
        pages = {A175},
          doi = {10.1051/0004-6361/202348804},
archivePrefix = {arXiv},
       eprint = {2311.18731},
 primaryClass = {astro-ph.GA},
       adsurl = {https://ui.adsabs.harvard.edu/abs/2025A&A...697A.175S}
}

@ARTICLE{Shuntov2025,
       author = {{Shuntov}, Marko and {Akins}, Hollis B. and {Paquereau}, Louise and {Casey}, Caitlin M. and {Ilbert}, Olivier and {Arango-Toro}, Rafael C. and {McCracken}, Henry Joy and {Franco}, Maximilien and {Harish}, Santosh and {Kartaltepe}, Jeyhan S. and {Koekemoer}, Anton M. and {Yang}, Lilan and {Huertas-Company}, Marc and {Berman}, Edward M. and {McCleary}, Jacqueline E. and {Toft}, Sune and {Gavazzi}, Rapha{\"e}l and {Achenbach}, Mark J. and {Bertin}, Emmanuel and {Brinch}, Malte and {Champagne}, Jackie and {Chartab}, Nima and {Drakos}, Nicole E. and {Egami}, Eiichi and {Endsley}, Ryan and {Faisst}, Andreas L. and {Fan}, Xiaohui and {Flayhart}, Carter and {Hartley}, William G. and {Hatamnia}, Hossein and {Gozaliasl}, Ghassem and {Gentile}, Fabrizio and {Jermann}, Iris and {Jin}, Shuowen and {Kakiichi}, Koki and {Khostovan}, Ali Ahmad and {K{\"u}mmel}, Martin and {Laigle}, Clotilde and {Laishram}, Ronaldo and {Lambrides}, Erini and {Liu}, Daizhong and {Lyu}, Jianwei and {Magdis}, Georgios and {Mobasher}, Bahram and {Moutard}, Thibaud and {Renzini}, Alvio and {Robertson}, Brant E. and {Schefer}, Marc and {Scognamiglio}, Diana and {Scoville}, Nick and {Sattari}, Zahra and {Sanders}, David B. and {Taamoli}, Sina and {Trakhtenbrot}, Benny and {Valentino}, Francesco and {Wang}, Feige and {Weaver}, John R. and {Yang}, Jinyl},
        title = "{COSMOS2025: The COSMOS-Web galaxy catalog of photometry, morphology, redshifts, and physical parameters from JWST, HST, and ground-based imaging}",
      journal = {arXiv e-prints},
         year = 2025,
        month = jun,
          eid = {arXiv:2506.03243},
        pages = {arXiv:2506.03243},
          doi = {10.48550/arXiv.2506.03243},
archivePrefix = {arXiv},
       eprint = {2506.03243},
 primaryClass = {astro-ph.GA},
       adsurl = {https://ui.adsabs.harvard.edu/abs/2025arXiv250603243S}
}

@ARTICLE{BAGPIPES,
       author = {{Carnall}, A.~C. and {McLure}, R.~J. and {Dunlop}, J.~S. and {Dav{\'e}}, R.},
        title = "{Inferring the star formation histories of massive quiescent galaxies with BAGPIPES: evidence for multiple quenching mechanisms}",
      journal = {\mnras},
         year = 2018,
        month = nov,
       volume = {480},
       number = {4},
        pages = {4379-4401},
          doi = {10.1093/mnras/sty2169},
archivePrefix = {arXiv},
       eprint = {1712.04452},
 primaryClass = {astro-ph.GA},
       adsurl = {https://ui.adsabs.harvard.edu/abs/2018MNRAS.480.4379C}
}

@ARTICLE{CLOUDY,
       author = {{Ferland}, G.~J. and {Chatzikos}, M. and {Guzm{\'a}n}, F. and {Lykins}, M.~L. and {van Hoof}, P.~A.~M. and {Williams}, R.~J.~R. and {Abel}, N.~P. and {Badnell}, N.~R. and {Keenan}, F.~P. and {Porter}, R.~L. and {Stancil}, P.~C.},
        title = "{The 2017 Release Cloudy}",
      journal = {\rmxaa},
         year = 2017,
        month = oct,
       volume = {53},
        pages = {385-438},
          doi = {10.48550/arXiv.1705.10877},
archivePrefix = {arXiv},
       eprint = {1705.10877},
 primaryClass = {astro-ph.GA},
       adsurl = {https://ui.adsabs.harvard.edu/abs/2017RMxAA..53..385F}
}

@article{Yang2023CEERS,title={CEERS Key Paper. VI. JWST/MIRI Uncovers a Large Population of Obscured AGN at High Redshifts},author={G. Yang and K. Caputi and C. Papovich and P. Haro and M. Bagley and P. Behroozi and E. Bell and L. Bisigello and V. Buat and D. Burgarella and Y. Cheng and N. Cleri and R. Davè and M. Dickinson and D. Elbaz and H. Ferguson and S. Finkelstein and N. Grogin and N. Hathi and M. Hirschmann and B. Holwerda and M. Huertas-Company and T. Hutchison and E. Iani and J. Kartaltepe and A. Kirkpatrick and D. Kocevski and A. Koekemoer and V. Kokorev and R. Larson and R. Lucas and P. Pérez-González and P. Rinaldi and L. Shen and J. Trump and A. D. L. Vega and L. Y. Aaron Yung and J. Zavala},journal={The Astrophysical Journal Letters},year={2023},volume={950},pages={L5},doi={10.3847/2041-8213/acd639}}

@article{Greene2024UNCOVER,title={UNCOVER Spectroscopy Confirms the Surprising Ubiquity of Active Galactic Nuclei in Red Sources at z > 5},author={J. Greene and I. Labbé and A. Goulding and L. Furtak and Iryna Chemerynska and V. Kokorev and P. Dayal and M. Volonteri and C. Williams and B. Wang 王 and D. Setton and A. Burgasser and R. Bezanson and H. Atek and G. Brammer and Sam E. Cutler and Robert Feldmann and S. Fujimoto and K. Glazebrook and Anna de Graaff and G. Khullar and J. Leja and D. Marchesini and M. Maseda and J. Matthee and T. Miller and R. Naidu and T. Nanayakkara and P. Oesch and R. Pan and C. Papovich and S. Price and P. V. van Dokkum and J. Weaver and K. Whitaker and A. Zitrin},journal={The Astrophysical Journal},year={2024},volume={964},pages={39},doi={10.3847/1538-4357/ad1e5f}}

@article{Kokorev2023UNCOVER,title={UNCOVER: A NIRSpec Identification of a Broad-line AGN at z = 8.50},author={V. Kokorev and S. Fujimoto and I. Labbé and J. Greene and R. Bezanson and P. Dayal and E. Nelson and H. Atek and G. Brammer and K. Caputi and Iryna Chemerynska and Sam E. Cutler and R. Feldmann and Y. Fudamoto and L. Furtak and A. Goulding and Anna de Graaff and J. Leja and D. Marchesini and T. Miller and T. Nanayakkara and P. Oesch and R. Pan and S. Price and D. Setton and R. Smit and M. Stefanon and B. Wang 王 and J. Weaver and K. Whitaker and C. Williams and A. Zitrin},journal={The Astrophysical Journal Letters},year={2023},volume={957},pages={L7},doi={10.3847/2041-8213/ad037a}}

@article{Kocevski2022CEERS,title={CEERS Key Paper. II. A First Look at the Resolved Host Properties of AGN at 3 < z < 5 with JWST},author={D. Kocevski and G. Barro and E. McGrath and S. Finkelstein and M. Bagley and H. Ferguson and S. Jogee and Guang Yang and M. Dickinson and N. Hathi and B. Backhaus and E. Bell and L. Bisigello and V. Buat and D. Burgarella and C. Casey and N. Cleri and M. Cooper and L. Costantin and D. Croton and E. Daddi and A. Fontana and S. Fujimoto and J. Gardner and E. Gawiser and M. Giavalisco and A. Grazian and N. Grogin and Yuchen Guo and P. Haro and M. Hirschmann and B. Holwerda and M. Huertas-Company and T. Hutchison and Kartheik G. Iyer and Brenda Jones and S. Juneau and J. Kartaltepe and L. Kewley and A. Kirkpatrick and A. Koekemoer and P. Kurczynski and A. L. Bail and A. Long and J. Lotz and R. Lucas and C. Papovich and L. Pentericci and P. P'erez-Gonz'alez and N. Pirzkal and M. Rafelski and S. Ravindranath and R. Somerville and A. Straughn and S. Tacchella and S. Wilkins and S. Wuyts and L. Y. Aaron Yung and J. Zavala},journal={The Astrophysical Journal Letters},year={2023},volume={946},pages={L14},doi={10.3847/2041-8213/acad00}}

@article{Kokorev2024A,title={A Census of Photometrically Selected Little Red Dots at 4 < z < 9 in JWST Blank Fields},author={V. Kokorev and K. Caputi and Jenny E. Greene and P. Dayal and M. Trebitsch and Sam E. Cutler and S. Fujimoto and I. Labb'e and T. Miller and E. Iani and R. Navarro-Carrera and P. Rinaldi},journal={The Astrophysical Journal},year={2024},volume={968},pages={38},doi={10.3847/1538-4357/ad4265}}

@article{Labbe2023,title={UNCOVER: Candidate Red Active Galactic Nuclei at 3 < z < 7 with JWST and ALMA},author={I. Labbé and J. Greene and R. Bezanson and S. Fujimoto and L. Furtak and A. Goulding and J. Matthee and R. Naidu and P. Oesch and H. Atek and G. Brammer and Iryna Chemerynska and D. Coe and Sam E. Cutler and P. Dayal and R. Feldmann and M. Franx and K. Glazebrook and J. Leja and M. Maseda and D. Marchesini and T. Nanayakkara and E. Nelson and R. Pan and C. Papovich and S. Price and K. Suess and B. Wang and J. Weaver and K. Whitaker and C. Williams and A. Zitrin},journal={The Astrophysical Journal},year={2025},volume={978},pages={92},doi={10.3847/1538-4357/ad3551}}

@article{Zhang2024Analysis,title={Analysis of Multi-epoch JWST Images of ∼300 Little Red Dots: Tentative Detection of Variability in a Minority of Sources},author={Zijian Zhang and Linhua Jiang and Weiyang Liu and Luis C. Ho},journal={The Astrophysical Journal},year={2025},volume={985},pages={119},doi={10.3847/1538-4357/adcb3e}}

@article{Kido2025Black,title={Black Hole Envelopes in Little Red Dots},author={Daisaburo Kido and K. Ioka and K. Hotokezaka and K. Inayoshi and Christopher M. Irwin},journal={Monthly Notices of the Royal Astronomical Society},year={2025},volume={544},pages={3407--3416},doi={10.1093/mnras/staf1898}}

@article{Zhang2025JWST,title={JWST Insights into Narrow-line Little Red Dots},author={Zijian Zhang and Linhua Jiang and Weiyang Liu and Luis C. Ho and K. Inayoshi},year={2026},journal={The Astrophysical Journal},volume={998},pages={170},doi={10.3847/1538-4357/ae33c4}}

@article{Li2024Little,title={Little Red Dots: Rapidly Growing Black Holes Reddened by Extended Dusty Flows},author={Zhengrong Li and K. Inayoshi and Kejian Chen and Kohei Ichikawa and Luis C. Ho},journal={The Astrophysical Journal},year={2025},volume={980},pages={36},doi={10.3847/1538-4357/ada5fb}}

@software{Brammer_msaexp_NIRSpec_analyis_2022,
author = {Brammer, Gabriel},
doi = {10.5281/zenodo.7299500},
month = nov,
title = {{msaexp: NIRSpec analyis tools}},
url = {https://github.com/gbrammer/msaexp},
version = {0.3},
year = {2022}
}

@ARTICLE{2025A&A...697A.189D,
       author = {{de Graaff}, Anna and {Brammer}, Gabriel and {Weibel}, Andrea and {Lewis}, Zach and {Maseda}, Michael V. and {Oesch}, Pascal A. and {Bezanson}, Rachel and {Boogaard}, Leindert A. and {Cleri}, Nikko J. and {Cooper}, Olivia R. and {Gottumukkala}, Rashmi and {Greene}, Jenny E. and {Hirschmann}, Michaela and {Hviding}, Raphael E. and {Katz}, Harley and {Labb{\'e}}, Ivo and {Leja}, Joel and {Matthee}, Jorryt and {McConachie}, Ian and {Miller}, Tim B. and {Naidu}, Rohan P. and {Price}, Sedona H. and {Rix}, Hans-Walter and {Setton}, David J. and {Suess}, Katherine A. and {Wang}, Bingjie and {Whitaker}, Katherine E. and {Williams}, Christina C.},
        title = "{RUBIES: A complete census of the bright and red distant Universe with JWST/NIRSpec}",
      journal = {\aap},
         year = 2025,
        month = may,
       volume = {697},
          eid = {A189},
        pages = {A189},
          doi = {10.1051/0004-6361/202452186},
archivePrefix = {arXiv},
       eprint = {2409.05948},
 primaryClass = {astro-ph.GA},
       adsurl = {https://ui.adsabs.harvard.edu/abs/2025A&A...697A.189D}
}

@ARTICLE{2024Sci...384..890H,
       author = {{Heintz}, Kasper E. and {Watson}, Darach and {Brammer}, Gabriel and {Vejlgaard}, Simone and {Hutter}, Anne and {Strait}, Victoria B. and {Matthee}, Jorryt and {Oesch}, Pascal A. and {Jakobsson}, P{\'a}ll and {Tanvir}, Nial R. and {Laursen}, Peter and {Naidu}, Rohan P. and {Mason}, Charlotte A. and {Killi}, Meghana and {Jung}, Intae and {Hsiao}, Tiger Yu-Yang and {Abdurro'uf} and {Coe}, Dan and {Arrabal Haro}, Pablo and {Finkelstein}, Steven L. and {Toft}, Sune},
        title = "{Strong damped Lyman-{\ensuremath{\alpha}} absorption in young star-forming galaxies at redshifts 9 to 11}",
      journal = {Science},
         year = 2024,
        month = may,
       volume = {384},
       number = {6698},
        pages = {890-894},
          doi = {10.1126/science.adj0343},
archivePrefix = {arXiv},
       eprint = {2306.00647},
 primaryClass = {astro-ph.GA},
       adsurl = {https://ui.adsabs.harvard.edu/abs/2024Sci...384..890H}
}

@ARTICLE{2024ApJ...976..193R,
       author = {{Roberts-Borsani}, Guido and {Treu}, Tommaso and {Shapley}, Alice and {Fontana}, Adriano and {Pentericci}, Laura and {Castellano}, Marco and {Morishita}, Takahiro and {Bergamini}, Pietro and {Rosati}, Piero},
        title = "{Between the Extremes: A JWST Spectroscopic Benchmark for High-redshift Galaxies Using {\ensuremath{\sim}}500 Confirmed Sources at z {\ensuremath{\geq}} 5}",
      journal = {\apj},
         year = 2024,
        month = dec,
       volume = {976},
       number = {2},
          eid = {193},
        pages = {193},
          doi = {10.3847/1538-4357/ad85d3},
archivePrefix = {arXiv},
       eprint = {2403.07103},
 primaryClass = {astro-ph.GA},
       adsurl = {https://ui.adsabs.harvard.edu/abs/2024ApJ...976..193R}
}

@ARTICLE{Meyer2025,
       author = {{Meyer}, Romain A. and {Roberts-Borsani}, Guido and {Oesch}, Pascal A. and {Ellis}, Richard S.},
        title = "{Probing patchy reionization with JWST: IGM opacity constraints from the Lyman {\ensuremath{\alpha}} forest of galaxies in legacy extragalactic fields}",
      journal = {\mnras},
         year = 2025,
        month = sep,
       volume = {542},
       number = {3},
        pages = {1952-1968},
          doi = {10.1093/mnras/staf1312},
archivePrefix = {arXiv},
       eprint = {2504.02683},
 primaryClass = {astro-ph.GA},
       adsurl = {https://ui.adsabs.harvard.edu/abs/2025MNRAS.542.1952M}
}

@ARTICLE{Veilleux87,
       author = {{Veilleux}, Sylvain and {Osterbrock}, Donald E.},
        title = "{Spectral Classification of Emission-Line Galaxies}",
      journal = {\apjs},
         year = 1987,
        month = feb,
       volume = {63},
        pages = {295},
          doi = {10.1086/191166},
       adsurl = {https://ui.adsabs.harvard.edu/abs/1987ApJS...63..295V}
}

@ARTICLE{Bosman2022,
       author = {{Bosman}, Sarah E.~I. and {Davies}, Frederick B. and {Becker}, George D. and {Keating}, Laura C. and {Davies}, Rebecca L. and {Zhu}, Yongda and {Eilers}, Anna-Christina and {D'Odorico}, Valentina and {Bian}, Fuyan and {Bischetti}, Manuela and {Cristiani}, Stefano V. and {Fan}, Xiaohui and {Farina}, Emanuele P. and {Haehnelt}, Martin G. and {Hennawi}, Joseph F. and {Kulkarni}, Girish and {Mesinger}, Andrei and {Meyer}, Romain A. and {Onoue}, Masafusa and {Pallottini}, Andrea and {Qin}, Yuxiang and {Ryan-Weber}, Emma and {Schindler}, Jan-Torge and {Walter}, Fabian and {Wang}, Feige and {Yang}, Jinyi},
        title = "{Hydrogen reionization ends by z = 5.3: Lyman-{\ensuremath{\alpha}} optical depth measured by the XQR-30 sample}",
      journal = {\mnras},
         year = 2022,
        month = jul,
       volume = {514},
       number = {1},
        pages = {55-76},
          doi = {10.1093/mnras/stac1046},
archivePrefix = {arXiv},
       eprint = {2108.03699},
 primaryClass = {astro-ph.CO},
       adsurl = {https://ui.adsabs.harvard.edu/abs/2022MNRAS.514...55B}
}

@ARTICLE{Rusakov2026,
       author = {{Rusakov}, V. and {Watson}, D. and {Nikopoulos}, G.~P. and {Brammer}, G. and {Gottumukkala}, R. and {Harvey}, T. and {Heintz}, K.~E. and {Damgaard}, R. and {Sim}, S.~A. and {Sneppen}, A. and {Vijayan}, A.~P. and {Adams}, N. and {Austin}, D. and {Conselice}, C.~J. and {Goolsby}, C.~M. and {Toft}, S. and {Witstok}, J.},
        title = "{Little red dots as young supermassive black holes in dense ionized cocoons}",
      journal = {\nat},
         year = 2026,
        month = jan,
       volume = {649},
       number = {8097},
        pages = {574-579},
          doi = {10.1038/s41586-025-09900-4},
archivePrefix = {arXiv},
       eprint = {2503.16595},
 primaryClass = {astro-ph.GA},
       adsurl = {https://ui.adsabs.harvard.edu/abs/2026Natur.649..574R}
}

@ARTICLE{Brazzini2025,
       author = {{Brazzini}, Matilde and {D'Eugenio}, Francesco and {Maiolino}, Roberto and {Juod{\v{z}}balis}, Ignas and {Ji}, Xihan and {Scholtz}, Jan and {Chang}, Seok-Jun},
        title = "{Ruling out dominant electron scattering in Little Red Dots' Rosetta Stone using multiple hydrogen lines}",
      journal = {\mnras},
         year = 2025,
        month = nov,
       volume = {544},
       number = {1},
        pages = {L167-L173},
          doi = {10.1093/mnrasl/slaf116},
archivePrefix = {arXiv},
       eprint = {2507.08929},
 primaryClass = {astro-ph.GA},
       adsurl = {https://ui.adsabs.harvard.edu/abs/2025MNRAS.544L.167B}
}

@ARTICLE{Sneppen2026,
       author = {{Sneppen}, A. and {Watson}, D. and {Matthews}, J.~H. and {Nikopoulos}, G. and {Allen}, N. and {Brammer}, G. and {Damgaard}, R. and {Heintz}, K.~E. and {Knigge}, C. and {Long}, K.~S. and {Rusakov}, V. and {Sim}, S.~A. and {Witstok}, J.},
        title = "{Inside the cocoon: a comprehensive explanation of the spectra of Little Red Dots}",
      journal = {arXiv e-prints},
         year = 2026,
        month = jan,
          eid = {arXiv:2601.18864},
        pages = {arXiv:2601.18864},
          doi = {10.48550/arXiv.2601.18864},
archivePrefix = {arXiv},
       eprint = {2601.18864},
 primaryClass = {astro-ph.GA},
       adsurl = {https://ui.adsabs.harvard.edu/abs/2026arXiv260118864S}
}

@ARTICLE{Arevalo-Gonzalez25,
       author = {{Arevalo-Gonzalez}, Flor and {Braun}, Titanilla and {Trussler}, James and {Conselice}, Christopher J. and {Harvey}, Thomas and {Adams}, Nathan and {Austin}, Duncan and {Li}, Qiong and {Juod{\v{z}}balis}, Ignas and {Nakajima}, Kimihiko},
        title = "{New methods of identifying AGN in the early Universe using spectroscopy and photometry in the JWST era}",
      journal = {\mnras},
         year = 2025,
        month = dec,
       volume = {544},
       number = {3},
        pages = {2737-2757},
          doi = {10.1093/mnras/staf1836},
archivePrefix = {arXiv},
       eprint = {2501.09585},
 primaryClass = {astro-ph.GA},
       adsurl = {https://ui.adsabs.harvard.edu/abs/2025MNRAS.544.2737A}
}

@ARTICLE{Kewley2001,
       author = {{Kewley}, L.~J. and {Dopita}, M.~A. and {Sutherland}, R.~S. and {Heisler}, C.~A. and {Trevena}, J.},
        title = "{Theoretical Modeling of Starburst Galaxies}",
      journal = {\apj},
         year = 2001,
        month = jul,
       volume = {556},
       number = {1},
        pages = {121-140},
          doi = {10.1086/321545},
archivePrefix = {arXiv},
       eprint = {astro-ph/0106324},
 primaryClass = {astro-ph},
       adsurl = {https://ui.adsabs.harvard.edu/abs/2001ApJ...556..121K}
}

@ARTICLE{Madau2024,
       author = {{Madau}, Piero and {Giallongo}, Emanuele and {Grazian}, Andrea and {Haardt}, Francesco},
        title = "{Cosmic Reionization in the JWST Era: Back to AGNs?}",
      journal = {\apj},
         year = 2024,
        month = aug,
       volume = {971},
       number = {1},
          eid = {75},
        pages = {75},
          doi = {10.3847/1538-4357/ad5ce8},
archivePrefix = {arXiv},
       eprint = {2406.18697},
 primaryClass = {astro-ph.CO},
       adsurl = {https://ui.adsabs.harvard.edu/abs/2024ApJ...971...75M}
}

@ARTICLE{Asthana2025,
       author = {{Asthana}, Shikhar and {Haehnelt}, Martin G. and {Kulkarni}, Girish and {Bolton}, James S. and {Gaikwad}, Prakash and {Keating}, Laura C. and {Puchwein}, Ewald},
        title = "{The impact of faint AGN discovered by JWST on reionization}",
      journal = {\mnras},
         year = 2025,
        month = oct,
       volume = {542},
       number = {4},
        pages = {2968-2986},
          doi = {10.1093/mnras/staf1387},
archivePrefix = {arXiv},
       eprint = {2409.15453},
 primaryClass = {astro-ph.GA},
       adsurl = {https://ui.adsabs.harvard.edu/abs/2025MNRAS.542.2968A}
}

@ARTICLE{Jiang2025,
       author = {{Jiang}, Danyang and {Jiang}, Linhua and {Sun}, Shengxiu and {Liu}, Weiyang and {Fu}, Shuqi},
        title = "{AGNs ruled out as the dominant source of cosmic reionization}",
      journal = {Nature Astronomy},
         year = 2025,
        month = dec,
       volume = {9},
        pages = {1890-1897},
          doi = {10.1038/s41550-025-02676-7},
archivePrefix = {arXiv},
       eprint = {2502.03683},
 primaryClass = {astro-ph.GA},
       adsurl = {https://ui.adsabs.harvard.edu/abs/2025NatAs...9.1890J}
}

@ARTICLE{Geris2026,
       author = {{Geris}, Sophia and {Maiolino}, Roberto and {Isobe}, Yuki and {Scholtz}, Jan and {D'Eugenio}, Francesco and {Ji}, Xihan and {Juod{\v{z}}balis}, Ignas and {Simmonds}, Charlotte and {Dayal}, Pratika and {Trinca}, Alessandro and {Schneider}, Raffaella and {Arribas}, Santiago and {Bhatawdekar}, Rachana and {Bunker}, Andrew J. and {Carniani}, Stefano and {Charlot}, St{\'e}phane and {Chevallard}, Jacopo and {Curtis-Lake}, Emma and {Johnson}, Benjamin D. and {Parlanti}, Eleonora and {Rinaldi}, Pierluigi and {Robertson}, Brant and {Tacchella}, Sandro and {{\"U}bler}, Hannah and {Venturi}, Giacomo and {Williams}, Christina C. and {Witstok}, Joris},
        title = "{JADES reveals a large population of low-mass black holes at high redshift}",
      journal = {\mnras},
         year = 2026,
        month = jan,
       volume = {545},
       number = {1},
          eid = {staf1979},
        pages = {staf1979},
          doi = {10.1093/mnras/staf1979},
archivePrefix = {arXiv},
       eprint = {2506.22147},
 primaryClass = {astro-ph.GA},
       adsurl = {https://ui.adsabs.harvard.edu/abs/2026MNRAS.545f1979G}
}

@ARTICLE{Ellis2025,
       author = {{Ellis}, Richard S},
        title = "{Galaxies and Black Holes in the First Billion Years}",
      journal = {arXiv e-prints},
         year = 2025,
        month = aug,
          eid = {arXiv:2508.16948},
        pages = {arXiv:2508.16948},
          doi = {10.48550/arXiv.2508.16948},
archivePrefix = {arXiv},
       eprint = {2508.16948},
 primaryClass = {astro-ph.GA},
       adsurl = {https://ui.adsabs.harvard.edu/abs/2025arXiv250816948E}
}

@ARTICLE{Calzetti2000,
       author = {{Calzetti}, Daniela and {Armus}, Lee and {Bohlin}, Ralph C. and {Kinney}, Anne L. and {Koornneef}, Jan and {Storchi-Bergmann}, Thaisa},
        title = "{The Dust Content and Opacity of Actively Star-forming Galaxies}",
      journal = {\apj},
         year = 2000,
        month = apr,
       volume = {533},
       number = {2},
        pages = {682-695},
          doi = {10.1086/308692},
archivePrefix = {arXiv},
       eprint = {astro-ph/9911459},
 primaryClass = {astro-ph},
       adsurl = {https://ui.adsabs.harvard.edu/abs/2000ApJ...533..682C}
}

@article{Tang2025, title={JWST/NIRSpec Observations of High-ionization Emission Lines in Galaxies at High Redshift},author={M. Tang and D. Stark and A. Plat and A. Feltre and H. Katz and P. Senchyna and Charlotte A. Mason and L. Whitler and Zuyi Chen and M. Topping},journal={The Astrophysical Journal},year={2025},volume={991},pages={217},doi={10.3847/1538-4357/adfd57}}

@ARTICLE{Chisholm2024,
       author = {{Chisholm}, J. and {Berg}, D.~A. and {Endsley}, R. and {Gazagnes}, S. and {Richardson}, C.~T. and {Lambrides}, E. and {Greene}, J. and {Finkelstein}, S. and {Flury}, S. and {Guseva}, N.~G. and {Henry}, A. and {Hutchison}, T.~A. and {Izotov}, Y.~I. and {Marques-Chaves}, R. and {Oesch}, P. and {Papovich}, C. and {Saldana-Lopez}, A. and {Schaerer}, D. and {Stephenson}, M.~G.},
        title = "{[Ne v] emission from a faint epoch of reionization-era galaxy: evidence for a narrow-line intermediate-mass black hole}",
      journal = {\mnras},
         year = 2024,
        month = nov,
       volume = {534},
       number = {3},
        pages = {2633-2652},
          doi = {10.1093/mnras/stae2199},
archivePrefix = {arXiv},
       eprint = {2402.18643},
 primaryClass = {astro-ph.GA},
       adsurl = {https://ui.adsabs.harvard.edu/abs/2024MNRAS.534.2633C}
}

@ARTICLE{Mazzolari2025,
       author = {{Mazzolari}, Giovanni and {Scholtz}, Jan and {Maiolino}, Roberto and {Gilli}, Roberto and {Traina}, Alberto and {L{\'o}pez}, Ivan E. and {{\"U}bler}, Hannah and {Trefoloni}, Bartolomeo and {D'Eugenio}, Francesco and {Ji}, Xihan and {Mignoli}, Marco and {Vito}, Fabio and {Vignali}, Cristian and {Brusa}, Marcella},
        title = "{Narrow-line AGN selection in CEERS: Spectroscopic selection, physical properties, and X-ray and radio analysis}",
      journal = {\aap},
         year = 2025,
        month = aug,
       volume = {700},
          eid = {A12},
        pages = {A12},
          doi = {10.1051/0004-6361/202451860},
archivePrefix = {arXiv},
       eprint = {2408.15615},
 primaryClass = {astro-ph.GA},
       adsurl = {https://ui.adsabs.harvard.edu/abs/2025A&A...700A..12M}
}

@ARTICLE{Carnall2017SpectRes,
 author = {{Carnall}, A. C.},
 title = {{SpectRes: A Fast Spectral Resampling Tool in Python}},
 journal = {arXiv e-prints},
 year = {2017},
 eprint = {1705.05165},
 archivePrefix = {arXiv},
 primaryClass = {astro-ph.IM},
 doi = {10.48550/arXiv.1705.05165}
}

@article{Davies2014Mixing,
 author = {Davies, Rebecca L. and Kewley, Lisa J. and Ho, I-Ting and Dopita, Michael A.},
 title = {Starburst--AGN mixing -- II. Optically selected active galaxies},
 journal = {\mnras}, year = {2014}, volume = {444}, pages = {3961--3974},
 doi = {10.1093/mnras/stu1740}
}

@article{Trump2015Dilution,
 author = {Trump, Jonathan R. and Sun, Mouyuan and Zeimann, Gregory R. and Luck, Cuyler and Bridge, Joanna S. and Grier, Catherine J. and Hagen, Alex and Juneau, Stephanie and Montero-Dorta, Antonio and Rosario, David J. and Brandt, W. Niel and Ciardullo, Robin and Schneider, Donald P.},
 title = {The Biases of Optical Line-Ratio Selection for Active Galactic Nuclei, and the Intrinsic Relationship between Black Hole Accretion and Galaxy Star Formation},
 journal = {\apj}, year = {2015}, volume = {811}, pages = {26},
 doi = {10.1088/0004-637X/811/1/26}
}

@article{Coil2015MOSDEF,
 author = {Coil, Alison L. and Aird, James and Reddy, Naveen and Shapley, Alice E. and Kriek, Mariska and Siana, Brian and Mobasher, Bahram and Freeman, William R. and Price, Sedona H. and Shivaei, Irene},
 title = {The MOSDEF Survey: Optical Active Galactic Nucleus Diagnostics at $z \sim 2.3$},
 journal = {\apj}, year = {2015}, volume = {801}, pages = {35},
 doi = {10.1088/0004-637X/801/1/35}
}

@article{Chemerynska2024LowMass,
 author = {Chemerynska, Iryna and Atek, Hakim and Dayal, Pratika and others},
 title = {The Extreme Low-mass End of the Mass-Metallicity Relation at $z\sim7$},
 journal = {The Astrophysical Journal Letters}, year = {2024}, volume = {976}, pages = {L15},
 doi = {10.3847/2041-8213/ad8dc9}
}

@article{Endsley2024Dwarf,
 author = {Endsley, Ryan and Stark, Daniel P. and Whitler, Lily and others},
 title = {The star-forming and ionizing properties of dwarf $z\sim6$--9 galaxies in JADES: insights on bursty star formation and ionized bubble growth},
 journal = {Monthly Notices of the Royal Astronomical Society}, year = {2024}, volume = {533}, pages = {1111--1142},
 doi = {10.1093/mnras/stae1857}
}

@ARTICLE{Papovich2026C3PO,
 author = {{Papovich}, Casey and {Ronayne}, Kaila and {Hu}, Weida and others},
 title = {Implications of Broad [O III] $\lambda$4364 and UV Line Emission in Two Little Red Dots at $z\approx7$--8},
 journal = {arXiv e-prints},
 year = {2026},
 eprint = {2608.04101},
 archivePrefix = {arXiv},
 primaryClass = {astro-ph.GA},
 url = {https://arxiv.org/abs/2608.04101}
}

@article{Gordon2003SMC,
 author = {Gordon, Karl D. and Clayton, Geoffrey C. and Misselt, K. A. and Landolt, Arlo U. and Wolff, Michael J.},
 title = {A Quantitative Comparison of the Small Magellanic Cloud, Large Magellanic Cloud, and Milky Way Ultraviolet to Near-Infrared Extinction Curves},
 journal = {\apj},
 year = {2003},
 volume = {594},
 pages = {279--293},
 doi = {10.1086/376774}
}

@article{Sandles2024Balmer,
 author = {Sandles, Lester and D'Eugenio, Francesco and Maiolino, Roberto and others},
 title = {JADES: Balmer decrement measurements at redshifts $4 < z < 7$},
 journal = {\aap}, year = {2024}, volume = {691}, pages = {A305},
 doi = {10.1051/0004-6361/202347119}
}

\appendix
\raggedbottom 
\section{Checks on the final samples}
\label{app.validation}

\subsection{Selection and spectral alignment}
\label{app.selection}
\label{sec.redshift_selection}
\label{app.alignment}

{All observational checks below use the final selections at $21\leq m_{\rm F444W}<27$, after excluding explicitly AGN-targeted sources. The samples contain 677 PRISM spectra, 199 lower-redshift G395M spectra and 167 higher-redshift G395M spectra; 159 of the latter have the common H$\gamma$ coverage used for attenuation correction. No individual diagnostic-line detection threshold is imposed.}

{We select secure photometric counterparts before applying the magnitude limits. Abell 370 source 2101494 and CAPERS EGS source 9027 are excluded because the available imaging does not securely associate a total F444W flux with the extracted spectrum. This counterpart criterion is distinct from both redshift quality and emission-line classification. The resulting F444W distributions are compared with COSMOS-Web in Sect.~\ref{sec.agn_target_selection}.}

{Table~\ref{tab.alignment_offsets} summarises the adopted local alignments relative to the membership redshift: $\Delta z=z_{\rm align}-z_{\rm mem}$ and $\Delta v=c\Delta z/(1+z_{\rm mem})$. The membership redshift sets selection, while the local fit aligns the emission lines. Spectra without a constrained local solution retain the reviewed visual/catalogue redshift. The lower-redshift G395M reference alignments include one reviewed discrepancy for which a comparison on identical pixels favours the visual solution. The blue H$\beta$+[O III] complex is used for alignment to avoid coupling it to the assumed H$\alpha$+[N II] decomposition.}

\begin{table*}

\caption{Alignment summary for the final samples.}
\label{tab.alignment_offsets}
\centering\small
\begin{tabular}{lrrrrrr}\hline
Sample & $N$ & $N_{\rm local}$ & $N_{\rm ref}$ & Median $\Delta z$ & Median $\Delta v$ & MAD($\Delta v$)\\
 & & & & & km s$^{-1}$ & km s$^{-1}$\\\hline
PRISM & 677 & 631 & 46 & $+0.00064$ & $+30$ & 90\\
G395M, lower redshift & 199 & 186 & 13 & $0.00000$ & 0 & 12\\
G395M, higher redshift & 167 & 163 & 4 & $-0.00405$ & $-144$ & 120\\\hline
\end{tabular}
\tablefoot{Offsets refer to adopted local fits. MAD is the unscaled median absolute deviation, not an error on the median. Velocity-grid spacings are 30 and 12 km s$^{-1}$ for PRISM and G395M, respectively.}
\end{table*}

\subsection{Choice of the number of spectra per sub-stack}
\label{app.K}
{We compare nested random subsets at $K=10$, 20, 30, 50 and 100 using the same final PRISM selection and measurement prescription. We retain 1291 independently generated ordered subsets of 100 distinct objects whose members all satisfy the final selection, and use their first $K$ members for each comparison. Conditional on this selection, each prefix is a uniform subset of the final catalogue. This supplies a paired comparison without changing the spectral processing, flux scale or magnitude limits.}

{The classifiable fractions are 75.0\%, 84.4\%, 86.7\%, 88.2\% and 85.6\%, respectively. Most of the improvement is obtained by $K=30$, with little additional gain at $K=50$. The corresponding AGN-like fractions are 41.4\%, 26.7\%, 19.8\%, 13.3\% and 4.3\% among classifiable draws. Their dependence on $K$ is expected for mixtures of line emission and is handled by using the same $K$ in the observations and calibration. These smaller paired controls establish the practical choice of subset size; the reported $K=30$ statistic uses the larger Monte Carlo run in Sect.~\ref{sec.results}.}

\subsection{Line measurements and covariance}
\label{app.continuum}
{The complete stacks in Fig.~\ref{fig.full_stack} and the sub-stacks are measured with the same local-baseline and line-integration procedure. For G395M continuum estimation, masks have half-width $4\lambda_{\rm obs}/1000$ around rest wavelengths 3726.03, 3728.82, 3868.76, 3889.05, 4101.74, 4340.47, 4363.21, 4861.33, 4958.92, 5006.84, 6300.30, 6363.78, 6548.05, 6562.80, 6583.45, 6716.44 and 6730.82\,\AA. Table~\ref{tab.continuum_windows} gives the integration and baseline-fitting intervals. All listed line masks are excluded from each local baseline fit; G395M additionally masks 4090--4115, 4355--4375, 3882--3902 and 6352--6375\,\AA.}

{For independent source spectra, the stack covariance is $C_{\rm stack}=\sum_i D_i C_i D_i$, where $D_i$ contains each source's normalised wavelength-dependent weights. The source covariances retain the correlations introduced by masked SpectRes resampling and smoothing. G395M also includes the local median-continuum Jacobian. For PRISM, native-noise realisations re-estimate the global continuum before applying the accepted spectral operators; the local residual baseline and line measurements are repeated on the resulting stacks. These controls preserve the dependence between the diagnostic fluxes and the Balmer decrement. They use observed spectra without adding a synthetic continuum.}

\begin{table}[t]

\caption{Rest-frame line masks/integration windows and local baseline-fitting intervals.}
\label{tab.continuum_windows}
\centering\small
\begin{tabular}{lrr}\hline
Line & Mask (\AA) & Fit interval (\AA)\\\hline
{[O II]} & 3680--3780 & 3280--4180\\
H$\beta$ & 4820--4910 & 4460--5270\\
{[O III]} & 4920--5050 & 4400--5570\\
{[O I]} & 6240--6340 & 5840--6740\\
H$\alpha$+[N II] & 6440--6670 & 5520--7590\\
{[S II]} & 6680--6780 & 6280--7180\\
{[Ne III]} (G395M) & 3855--3882 & 3747--3990\\
H$\gamma$ (G395M) & 4325--4355 & 4205--4475\\\hline
\end{tabular}
\tablefoot{All listed line masks are excluded from each local baseline fit; fitting intervals are clipped to usable spectral coverage.}
\end{table}

\subsection{Individual Balmer information and stack attenuation}
\label{app.balmer}
\label{sec.dust_uncertainty}
{H$\alpha$ and H$\beta$ have usable coverage in all 677 PRISM and 199 lower-redshift G395M spectra, and in 39 of the 167 higher-redshift spectra. The individual profile assessment supplies 670 accepted-profile H$\alpha$/H$\beta$ likelihoods: 396 have both lines at S/N $\geq5$, and 274 have weaker usable measurements. The remaining covered spectra require more complex profiles or further profile assessment. These categories do not impose a detection cut on the analysis samples. For higher-redshift sources without H$\alpha$, the common H$\gamma$ coverage enables the stack-level decrement measurement.}

{To assess the practical impact of attenuation on the diagnostic ratios, we stack the 290 PRISM and 95 lower-redshift G395M sources with accepted individual profiles and both H$\alpha$ and H$\beta$ detected at S/N $\geq5$. Their stack Balmer decrements are 3.55 and 3.19, respectively. For the effective attenuation inferred from these decrements, the adopted correction increases [O I]/H$\alpha$ by only 3.0\% and 1.5\%, and decreases [O III]/H$\beta$ by 2.3\% and 1.1\%, respectively. These shifts are smaller than 0.014 dex along either BPT axis, reflecting the close wavelength separation of the lines in each ratio. This illustrates why attenuation has a modest effect on these diagnostics.  On identical retained $K=30$ subsets, attenuation correction changes the AGN-like fraction from 22.31\% to 21.09\% for PRISM, from 34.98\% to 34.62\% for lower-redshift G395M, and from 21.75\% to 20.21\% for the 159-source higher-redshift sample. The correction is therefore modest for these diagnostics, while being applied consistently to every classifiable sub-stack.}

{We isolate decrement uncertainty by comparing identical perturbed spectra with either the unperturbed decrement held fixed or the decrement re-estimated jointly with the diagnostic lines. Only subsets containing final-sample members are retained. The PRISM control contains 14599 paired perturbations, of which 11622 are classifiable in both treatments and in the unperturbed stack. The G395M controls contain 96 and 81 fixed subsets with 64 perturbations each, giving 2838 and 5110 common-classifiable realisations. Global continuum uncertainty is included through native-noise realisations for PRISM and conditional covariance propagation for G395M; local baselines and line measurements are repeated in every perturbation.}

{Re-estimating attenuation changes the classified-subset fraction by $+0.043$, $-0.035$ and $-0.235$ percentage points for PRISM, lower-redshift G395M and higher-redshift G395M, respectively. The corresponding RMS shifts in $(x,y)$ are $(0.0016,0.0012)$, $(0.0116,0.0088)$ and $(0.0318,0.0235)$ dex, where $y=\log([\mathrm{O\,III}]/\mathrm{H}\beta)$ and $x$ is the relevant diagnostic ratio. These paired tests show that decrement uncertainty adds little to the classification changes produced by line-measurement uncertainty in these samples. They assess measurement sensitivity, separately from the population-calibration dispersion in Sect.~\ref{sec.uncertainty_method}.}

\end{document}